\documentclass[aps,prl,reprint,floatfix,amsmath,amssymb]{revtex4-2}
\usepackage[T1]{fontenc}
\usepackage{lmodern,graphicx,booktabs,bm,mathtools}
\usepackage{microtype}
\usepackage{xcolor}
\definecolor{linktone}{HTML}{145469}
\usepackage[colorlinks=true,linkcolor=linktone,citecolor=linktone,urlcolor=linktone,pdfencoding=auto,psdextra]{hyperref}
\newcommand{\lead}[1]{\par\indent\textit{#1}---\ignorespaces}
\newcommand{\ket}[1]{\lvert #1\rangle}
\newcommand{\bra}[1]{\langle #1\rvert}

\newcommand{\ii}{\mathrm{i}}
\newcommand{\dd}{\mathrm{d}}

\newcommand{\Rea}{\operatorname{Re}}

\begin{document}
\title{Hiding and Revealing Spatial Bath Correlations\texorpdfstring{\\}{ }in Local Spectra via Quantum Interference}
\hypersetup{pdftitle={Hiding and Revealing Spatial Bath Correlations in Local Spectra via Quantum Interference}}
\author{Luofei Wang}
\author{Ziheng Zhang}
\author{Zhang-Qi Yin}
\email[Corresponding author\enspace]{zqyin@bit.edu.cn}
\affiliation{School of Physics, Beijing Institute of Technology, Beijing 100081, China}
\hypersetup{pdfauthor={Luofei Wang, Ziheng Zhang, and Zhang-Qi Yin}}
\begin{abstract}
Spatial bath correlations govern path coherence and are often probed at
two sites. In networks with real hopping, a local electron-addition
spectrum is blind to all vibrational correlations between accessible arms
if and only if interference cancels bare interarm transfer at all times.
In an Aharonov--Bohm cage a static gate restores transfer at fixed flux.
For real linear coupling to thermal harmonic modes at fixed temperature
and local force spectra, one gated spectrum determines the cross spectrum
and predicts the full two-arm visibility curve, including revivals, under
pure dephasing. In a spring chain it reveals velocity correlations even
when the equal-time force covariance vanishes. Building on this principle,
we propose ancilla-free Ramsey readout of a single superconducting qubit
to probe correlations between storage modes without remote detectors.
\end{abstract}
\maketitle

\begin{figure}[!t]
\centering
\includegraphics[width=\columnwidth]{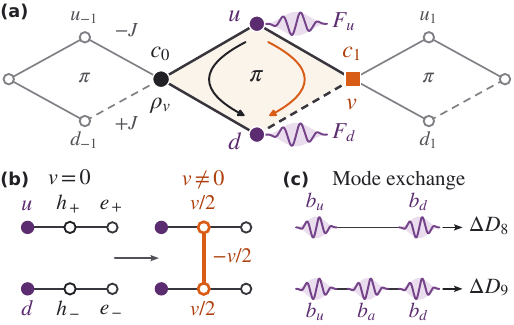}
\caption{(a) The two routes between $u$ and $d$ enclose a
phase $\pi$ (solid bonds $-J$, dashed $+J$, $J>0$). We measure
$\rho_v$ at $c_0$ and gate $c_1$. (b) At $v=0$ the routes cancel,
leaving two chains with hopping $-\sqrt2J$. The gate shifts
$h_\pm$ by $v/2$ and mixes them by $-v/2$. (c) The modes
$b_u,b_d$ exchange quanta directly or via $b_a$. For the $n$th
spectral moment $M_n$, let $D_n=M_n(+\epsilon)-M_n(-\epsilon)$.
The change $\Delta D_n$ upon reversing $F_d$ (original minus
reversed) first appears at $n=8$ for one link and $n=9$ for two.
We used 6.3astra to prepare this figure.}
\label{fig:geometry}
\end{figure}

\lead{Introduction}In open quantum systems, spatial correlations
in the environment can determine whether two interfering paths
remain coherent~\cite{phasebath,channels}. Even at fixed local
noise spectra, independent energy fluctuations on the arms of an
interferometer scramble their relative phase and wash out the
fringes, whereas identical fluctuations shift both paths together
and leave interference intact. When such two-path loops are
assembled into a lattice, magnetic flux controls bare transport
through the same relative phase via the Aharonov--Bohm (AB)
effect~\cite{abphase}. Destructive interference can then confine a
particle to a finite cluster of sites, an AB cage~\cite{cages}. In
the diamond chain [Fig.~\ref{fig:geometry}(a)], two equivalent
arms $u$ and $d$ connect neighboring hubs $c_0$ and $c_1$. At half
a flux quantum per diamond, the bare amplitudes from $c_0$ to
$c_1$ differ in phase by $\pi$ and cancel, flattening all three
bands and confining light in a photonic lattice to breathing
oscillations within a single cage~\cite{photonic}.

Breaking this confinement requires disrupting the cancellation
between paths. While interactions allow two caged particles to
propagate together as a pair~\cite{paircage,plaquette} or escape
in dipolar Rydberg arrays~\cite{rydberg}, even a single particle
can delocalize when on-site energies shift unequally across the
two arms. Longhi predicted that correlated binary disorder can
thereby restore ballistic transport~\cite{inversecage}. In an ultracold gas with binary disorder,
equal shifts on both arms preserved caging whereas opposite
shifts enhanced spreading~\cite{atoms}. Excitations in a ten-transmon array
likewise spread farther for opposite detunings~\cite{array}.
Spatial correlations with identical single-arm statistics thus
govern propagation across the cage.

Coupling the arms to vibrations makes these energy shifts
dynamical and quantum mechanical. Asymmetric fluctuations can
record an electron's path~\cite{visibility,detector} and modify
interference in transport through quantum dots and molecular
junctions~\mbox{\cite{bruder,junction,vibrations,junctionexpt,kubala}}.
Phonons leave signatures in the electrical response of coupled
dots~\cite{ueda,hofmann} and mediate path interference in
molecular energy transfer~\cite{transfer}.
Two-dimensional spectroscopy resolves nonlocal
electron--phonon coupling~\cite{mode2d},\pagebreak{} while spatial correlations
in site energies can shape linear absorption~\cite{strumpfer}
and double-quantum linewidths~\cite{linewidth}. Spatial noise
correlations are often probed with two qubits~\cite{crossnoise,multinoise,vonl}.
A single impurity spanning two sites can probe density
correlations~\cite{elliott}, and a local probe can measure
the spectral density of a bosonic network~\cite{nokkala}.

\begin{figure}[!t]
\centering
\includegraphics[width=\columnwidth]{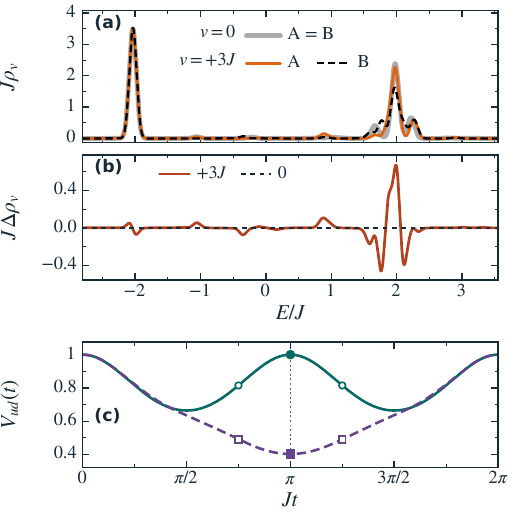}
\caption{Two-link vacuum bath [Fig.~\ref{fig:geometry}(c)] with
$F_u=g(b_u+b_u^\dagger)$, $F_d=\pm g(b_d+b_d^\dagger)$
($+$ in A, $-$ in B) and $g=0.64J$.
(a) Source spectra at $v=0$ (gray for both samples) and
$+3J$ (solid orange for A, dashed black for B).
Gaussian broadening ($\sigma=0.055J$) is for display only.
(b) Difference $\Delta\rho_v=\rho_v^{\rm A}-\rho_v^{\rm B}$ at fixed $v$.
At $E/J=1.988$, $J\Delta\rho_{+3J}\simeq 2.230-1.558=0.672$.
(c) Two-arm visibility with hopping off. Curves give the analytic
result. Symbols show direct evolution in Fock space.
At $Jt=\pi$ (filled symbols) A and B give 1 and 0.4024.}
\label{fig:spectra}
\end{figure}

Can the electron-addition spectrum at the source $c_0$ alone
reveal how the arms fluctuate together? At the opposite hub $c_1$,
forward paths arriving through $u$ and $d$ interfere directly, so
cross-cage spreading responds immediately to interarm
correlations. At the source $c_0$, by contrast, separate round
trips to $u$ and to $d$ sample only each arm's own bath. For the
return amplitude at $c_0$ to sense cross-correlations, a single
trajectory must propagate from one arm to the other before
returning. At zero gate voltage, the bare routes between $u$ and
$d$ via $c_0$ and $c_1$ cancel at all times. The two vibrational
networks in Fig.~\ref{fig:spectra}(a) thus yield identical spectra
at $c_0$, even though their occupations of $c_1$ differ nearly
eightfold at~$Jt=3$ and pure-dephasing fringes at~$Jt=\pi$ revive
fully in one~sample while retaining only $40\%$ visibility in the
other~[Fig.~\ref{fig:spectra}(c)].

Here we prove that in any real hopping network where an electron
from the source can reach both arms, the source spectrum is blind
to all changes in vibrational correlations at fixed local dynamics
if and only if bare interarm transfer vanishes at all times. In
the cage, a static gate on $c_1$ restores this transfer at fixed
flux while the ungated spectrum furnishes an in~situ local
baseline. For real linear coupling to thermal harmonic modes at
fixed temperature and local force spectra, one complete gated
spectrum with hopping on uniquely determines the cross spectrum
and predicts the full two-arm visibility curve with hopping off
[Eq.~(\ref{eq:unique})]. In a pinned spring chain this
gate-switched response reveals dynamical velocity correlations
even when equal-time force covariance vanishes, and in circuit~QED
it enables ancilla-free Ramsey readout of a single superconducting
qubit to probe correlations between storage modes without remote
detectors.
\pagebreak

\lead{A criterion for real hopping networks}An electron
enters at $c_0$ in a network with bounded real symmetric
hopping matrix $T$. Vibrations shift the energies of two
sites $u,d$ by $F_u,F_d$. A static gate shifts the energy of
$c_1$ by $v$. With $\hbar=1$ the Hamiltonian is
\begin{equation}
 H_v=T_v+H_m+P_uF_u+P_dF_d,\qquad T_v=T+vP_{c_1} .
 \label{eq:H}
\end{equation}
Here $P_j=\ket j\bra j$ and $F_i$ is the force on arm $i$.
The vibrations start in equilibrium under $H_m$ at
$\beta=1/(k_{\rm B}T_{\rm m})$, including zero temperature.

Adding an electron at $c_0$ to an empty lattice can excite
different vibrational states. The distribution of energy
changes $E$ is the electron-addition spectral function at
$c_0$~\cite{randeria,jankovic}, here called the \emph{source spectrum} $\rho_v$. Each
transition contributes its squared matrix element times
the initial thermal probability.

Its Fourier transform is the return amplitude
\begin{align}
 A_v(t)&=\int e^{-\ii Et}\,\dd\rho_v(E) \nonumber\\
 &=\big\langle e^{\ii H_m t}\bra{c_0} e^{-\ii H_v t}\ket{c_0}
                \big\rangle_\beta .
 \label{eq:amp}
\end{align}
Free evolution subtracts the initial vibrational energy.
The return probability alone loses the phase of $A_v$.

To vary only how the arms share vibrations, we match
samples A and B \emph{separately on each arm}. For each $i=u,d$,
a bath unitary maps $H_m$, $F_i$ and the initial state of A to
those of B. The two unitaries may differ.

The resolvent $G_{ij}(z)=\bra i(zI-T)^{-1}\ket j$ describes bare
electronic propagation from $j$ to $i$~\cite{zero,zeromixed}. Suppose
the source reaches both sites, $G_{c_0u},G_{c_0d}\not\equiv0$.
We find~\cite{sm}
\[
 \rho_0^{\rm A}=\rho_0^{\rm B}\ \text{for all matched pairs}
 \quad\Longleftrightarrow\quad G_{ud}(z)\equiv0 .
\]
This identity means that the bare transfer amplitude
$\bra u e^{-\ii Tt}\ket d$ vanishes for every $t$, or equivalently
$(T^j)_{ud}=0$ for every $j\ge0$. A zero at a single energy
does not suffice.

For $G_{ud}\equiv0$ the spans of $T^j\ket u$ and $T^j\ket d$ are
orthogonal. Each sees one force even in an anharmonic
bath. With transfer, two coupled vacuum modes can give
distinct spectra at identical equal-time statistics~\cite{sm}.

For $G^{(v)}=(zI-T_v)^{-1}$ the rank-one identity gives
\begin{equation}
 G^{(v)}_{ud}=G_{ud}+\frac{vG_{u c_1}G_{c_1 d}}{1-vG_{c_1c_1}} .
 \label{eq:gate}
\end{equation}
GPT assisted in deriving Eq.~(\ref{eq:gate}).
If $G_{ud}\equiv0$, any $v\ne0$ restores transfer at a gate site with
$G_{u c_1}G_{c_1d}\not\equiv0$. The source is always such a site~\cite{sm}.

\lead{A static gate in a cage}In Fig.~\ref{fig:geometry}(a) the routes
$u$--$c_0$--$d$ and $u$--$c_1$--$d$ contribute $J^2$ and $-J^2$.
To see why cancellation persists beyond two hops, take
$h_\pm=(c_0\pm c_1)/\sqrt2$ and
$e_\pm=[u_{-1}-d_{-1}\pm(u_1+d_1)]/2$.
At $v=0$ the network splits into two independent chains,
$u$--$h_+$--$e_+$ and $d$--$h_-$--$e_-$ [Fig.~\ref{fig:geometry}(b)].
Since $c_0=(h_++h_-)/\sqrt2$, the source spectrum is the
average of two spectra, each sensitive to only one force.

\begingroup\widowpenalty=10000\clubpenalty=10000
Energy shifts $v_0,v_1$ at $c_0,c_1$ couple the chains by
\mbox{$(v_0-v_1)/2$}. Equal shifts preserve cancellation. Gating
$c_1$ alone leaves both two-hop amplitudes intact but adds
a factor $v$ to the second route at third order, giving
$(T_v^3)_{ud}=-vJ^2$.\par
\endgroup

\lead{From one spectrum to two-arm coherence}Consider
thermal harmonic modes and zero-mean forces linear
in their coordinates with real coefficients. The free
correlations $C_{ij}(t)=\langle F_i(t)F_j(0)\rangle_\beta=\int e^{-\ii\omega t}\dd\nu_{ij}(\omega)$
determine the Gaussian bath response~\cite{tamascelli}.
At fixed temperature and local spectra $\nu_{ii}$, we vary the
real signed cross spectrum $\nu=\nu_{ud}=\nu_{du}$. We assume
finite force variances and well-defined dynamics. Write
$C=C_{ud}$ and $\Delta X=X^{\rm A}-X^{\rm B}$ at identical settings.

Hopping stays on during spectroscopy. In a separate
pure-dephasing experiment~\cite{purepath}, prepare $(\ket u+\ket d)/\sqrt2$,
suppress hopping for time $t$ and recombine. The fringe
visibility is
\[
 V_{ud}(t)=\left|\left\langle
 e^{\ii(H_m+F_d)t}e^{-\ii(H_m+F_u)t}
 \right\rangle_\beta\right| .
\]
For a source adjacent to both sites and $G_{ud}^{(v)}\not\equiv0$,
\begin{equation}
 \rho_v^{\rm A}=\rho_v^{\rm B}
 \;\Longleftrightarrow\; \nu^{\rm A}=\nu^{\rm B}
 \;\Longleftrightarrow\; V_{ud}^{\rm A}(t)=V_{ud}^{\rm B}(t).
 \label{eq:unique}
\end{equation}
The forces act successively on a return path and on
separate branches during dephasing. One complete
spectrum with hopping on thus predicts the full visibility
curve with hopping off. The difference
$F_-=F_u-F_d$ governs dephasing through
$-\partial_t^2\ln V_{ud}(t)=\Rea\langle F_-(t)F_-(0)\rangle_\beta$.
This fixes the even part of the spectrum of $F_-$,
$\nu_-=\nu_{uu}+\nu_{dd}-2\nu$. Detailed balance fixes the rest~\cite{sm}.
On the open chain $u$--$c_0$--$d$, $(T^2)_{ud}\ne0$ and Eq.~(\ref{eq:unique})
holds at $v=0$. In the cage it holds for every $v\ne0$.
The gate switches sensitivity to $\nu$ on and off at fixed
hopping and flux. The ungated source spectrum $\rho_0$ is
independent of $\nu$. It provides an in situ reference for
calibrating a common local spectrum [Eq.~(\ref{eq:recursion})] and for
differential Ramsey readout [Eq.~(\ref{eq:ramsey})].

\lead{A coherence revival}For two links [Fig.~\ref{fig:geometry}(c)], $H_m=b^\dagger Kb$
with boson annihilators $b=(b_u,b_a,b_d)^T$, site energies $2J$
and coupling $J/\sqrt2$ per link. Reversing $F_d$ preserves both
local force spectra. The source spectra coincide at $v=0$
but differ near $2J$ at $v=+3J$ [Fig.~\ref{fig:spectra}(a),(b)].

In A, $F_-$ couples only to the $2J$ mode. At $Jt=\pi$
this mode completes a cycle, so the two arms leave the
oscillators in the same state up to a phase. In B, $F_-$
couples equally to the $J$ and $3J$ modes. After half a cycle
and one and a half cycles, respectively, their displacements
differ maximally between arms. Hence $V_{ud}^{\rm A}=1$ and
$V_{ud}^{\rm B}=\exp[-20g^2/(9J^2)]$. Both revive at $Jt=2\pi$
[Fig.~\ref{fig:spectra}(c)].

Spreading each line arbitrarily within $0.1J$ of its center
at fixed weight still gives $V_{ud}(\pi/J)$ near unity in A
and below one half in B for Fig.~\ref{fig:spectra}~\cite{sm}.

\lead{Why one spectrum suffices}Hopping does not commute
with $P_iF_i$, so the order of hops and phonon exchanges
matters. The inversion in Ref.~\cite{ivander} uses a full dynamical
map. Learning Gaussian noise on a lattice can use local controls
and product measurements~\cite{montana}. Here one diagonal
return amplitude $A_v(t)$ suffices.

On a bounded band, distinct cross spectra differ in
some moment $C_k=\int\omega^k\dd\nu$. Take the first such $k$ and
the least $m$ with $(T_v^m)_{ud}\ne0$~\cite{walk}. The source moments
$M_n(v)=\int E^n\dd\rho_v$ first differ at order $n$ given by
\begin{align}
 n&=4+m+k,\nonumber\\
 \Delta M_n(v)&=2T_{c_0u}(T_v^m)_{ud}T_{dc_0}
                \binom{m+k}{m}\Delta C_k .
 \label{eq:first}
\end{align}
Two source hops, two forces and $m$ steps give $4+m$.
The binomial counts ways to place $k$ vibrational energies
in $m+1$ slots. Both orders give the same weight.

\begin{figure}[!t]
\centering
\includegraphics[width=\columnwidth]{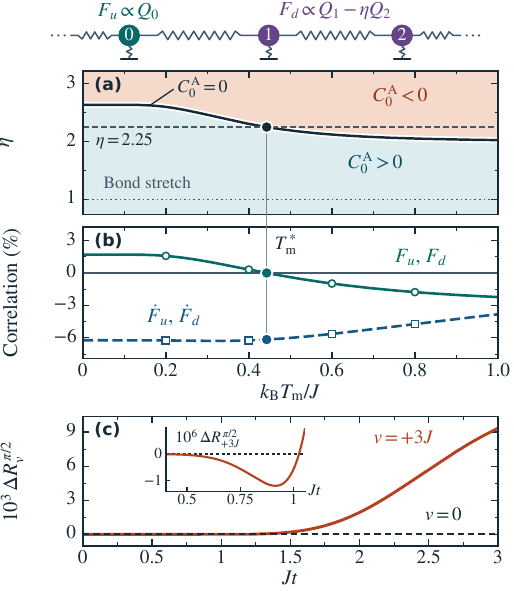}
\caption{Infinite pinned chain with dispersion $\omega_q^2=J^2(5-4\cos q)$,
$\lambda=J^{3/2}$ and $\epsilon=3J$. The sketch shows A. Sample B
reverses $F_d$ [Eq.~(\ref{eq:thermal})]. (a) Sign of the equal-time covariance
$C_0^{\rm A}=\langle F_u F_d\rangle_\beta^{\rm A}$. The zero curve
$\eta=X_1/X_2$ spans $2<\eta<2.63457\ldots$ at positive
finite temperature, excluding a simple bond stretch
($\eta=1$, dotted). (b) Correlation coefficients for forces and
their time derivatives at $\eta=2.25$ in A. Lines give the infinite
chain. Open symbols use Eq.~(\ref{eq:velocity}) on a ten-site cage and
rms fluctuations on a 64-site ring. At $k_{\rm B}T_{\rm m}^*/J\simeq0.443$
(filled dots) only the force correlation vanishes.
(c) Source Ramsey quadrature difference $\Delta R_v^{\pi/2}$ at
$T_{\rm m}^*$ for $v=0,+3J$. The inset resolves the negative
$t^9$ onset before the sign reversal.}
\label{fig:spring}
\end{figure}

On unbounded bands, even all moments can fail to
distinguish spectra. Interpolate $C$ from B to A at fixed
local spectra. Differentiating the return selects forces
on opposite arms separated by time $\tau$. Integrating back
and taking four time derivatives gives~\cite{sm}
\begin{equation}
 \partial_t^4\Delta A_v(t)=b(t)\Delta C(t)
           +\int_0^t \mathcal K(t,\tau)\Delta C(\tau)\,\dd\tau .
 \label{eq:volterra}
\end{equation}
\begingroup\clubpenalty=10000
Near zero the coefficient and kernel satisfy
$b(t)\sim 2T_{c_0u}T_{dc_0}(T_v^m)_{ud}(-\ii t)^m/m!$
and $|\mathcal K(t,\tau)|\le {\rm const.}\,\tau^m$.
For identical returns, $t^m|\Delta C(t)|$ is bounded by a constant
times its integral and hence vanishes locally. Equilibrium
analyticity then determines $\nu$ from the exact return
on any interval $0<t<t_0$~\cite{sm}.\par
\endgroup

With transfer, Eq.~(\ref{eq:unique}) extends to remote sources
if $(T_v^j)_{ic_0}$ first becomes nonzero at the same $j=p$
for both $i=u,d$. The order in Eq.~(\ref{eq:first}) becomes
$2+2p+m+k$~\cite{sm}.

\begin{figure*}[!t]
\centering
\includegraphics[width=\textwidth]{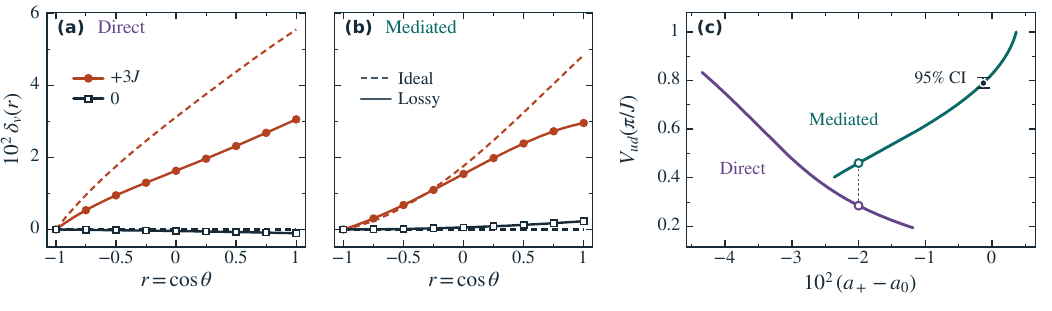}
\caption{Ramsey readout of the source qubit $c_0$ in a ten-transmon
cage with direct or mediated mode exchange [Fig.~\ref{fig:geometry}(c)].
We use $Jt=6$, $g=0.64J$, $J/(2\pi)=1$ MHz and $(\cos\phi,\sin\phi)=(12,5)/13$.
(a),(b) Varying the drive phase $\theta$ on $d$ sets $r=\cos\theta$.
At each detuning $v=0,+3J$ of $c_1$, we plot the change
$\delta_v(r)=a_v(r)-a_v(-1)$ in the probability of assigning $c_0$ to its excited state.
Ideal (dashed) and lossy (solid, storage lifetime $T_c=100\,\mu{\rm s}$, dispersive shift $\chi=0.1J$, measured qubit lifetimes)
curves include the readout slope $\mathcal V=0.902$ and false-positive probability $\alpha=0.038$. Symbols show independent ten-site propagations.
(c) Ideal two-arm visibility with hopping off versus the lossy gate difference
$a_+-a_0=\mathcal V W_\phi/2$ at the same $r$ ($a_+\equiv a_{+3J}$).
The same reading $-0.020$ predicts different visibilities in the two networks (open circles).
The black point and 95\% confidence interval use $11\,451\,000$ simulated trials
for two links at $r=1/2$ with zero systematic bias~\cite{sm}.}
\label{fig:device}
\end{figure*}

\lead{What the spectral moments reveal}The moments identify
which correlations govern the initial return. We probe
the signal directly at finite times by Ramsey interferometry
[Figs.~\ref{fig:spring}(c) and \ref{fig:device}], without integrating spectral tails
or taking high-order derivatives of the data.

In the cage $m=3$ for $v\ne0$. To isolate the response
odd in the gate, take $D_n=M_n(+\epsilon)-M_n(-\epsilon)$
with $\epsilon>0$. At the first unequal cross moment $C_k$,
Eq.~(\ref{eq:first}) gives
\begin{equation}
 \Delta D_{7+k}=-4\epsilon J^4\binom{k+3}{3}\Delta C_k .
 \label{eq:order}
\end{equation}
For related electron--phonon sum rules see
Refs.~\cite{moments,goodvin,hubbardsum,recurrence}. Here $M_5$ probes only
the sum of the first moments of the local force spectra
[Eq.~(S21) of Ref.~\cite{sm}]. The covariances $C_0=\langle F_u F_d\rangle_\beta$
and $C_2=\langle\dot F_u\dot F_d\rangle_\beta$ enter at orders seven and nine, respectively.

If both arms share one unknown local spectrum, with
moments $\ell_k=\int\omega^k\dd\nu_{uu}$, the moments of $\nu_-$ are
$d_k=2(\ell_k-C_k)$. Comparing $+\epsilon$ with zero instead gives
$\mathcal Q_n=M_n(+\epsilon)-M_n(0)$ and
\begin{align}
 M_{4+k}(0)&=2J^2\ell_k+R_k,\nonumber\\
 \mathcal Q_{7+k}&=\epsilon J^4\binom{k+3}{3}d_k+\widetilde R_k .
 \label{eq:recursion}
\end{align}
Only lower force moments and known electronic
parameters enter $R_k,\widetilde R_k$~\cite{sm}. Thus $\rho_0$ yields $\ell_k$ and the
gate response gives $d_k$, fixing both spectra on a bounded band.

In Fig.~\ref{fig:spectra}, reversing $F_d$ reverses $C_k^{\rm A}=g^2(K^k)_{ud}$.
Two exchange steps connect the modes, so $k=2$. Both
normalized spectra $\nu_-/d_0$ have mean $2J$, but their
variances are 0 and $J^2$. The first eight electronic moments
match at each gate, while $\Delta D_9=-40\epsilon J^6g^2$.
Here $\Delta D_{10}=12J\Delta D_9$ adds no information. With three
links, $D_{10}$ resolves opposite third central moments at
fixed mean and variance~\cite{sm}.

Gating $c_0$ reverses the leading difference even after
centering. Unequal bonds can spoil ungated cancellation,
but $\mathcal Q_{7+k}$ still changes first for arbitrary detunings
and nonzero real loop hoppings without $c_0$--$c_1$ or $u$--$d$
shortcuts~\cite{sm}.

\lead{A zero of the force covariance}For mass-weighted
coordinates $Q$ and conjugate momenta $p=\dot Q$, let
$H_m=(p^Tp+Q^TDQ)/2$ with positive stiffness matrix $D$. Forces proportional to
distinct coordinates give $C_1=0$ by the double-commutator
sum rule~\cite{sumrule}. In a pinned network of positive
springs, the thermal covariances~\cite{anders} give positive
displacement and negative momentum correlations even between
distant connected sites~\cite{sm}.

On three consecutive sites of a pinned chain take
\begin{equation}
 F_u=\lambda Q_0,\qquad
 F_d=\pm\lambda(Q_1-\eta Q_2)/\sqrt{1+\eta^2} ,
 \label{eq:thermal}
\end{equation}
with $+$ in A and $-$ in B. The profiles have fixed norm
$|\lambda|>0$ and disjoint support, so $C_1=0$. Subtracting B
from A cancels local terms. In Fig.~\ref{fig:device} a $\pi$ shift of the
drive phase reverses $F_d$ on the same device.

For any gate on $c_1$, $M_1=0$ and $M_4=16J^4+J^2L$
fixes $L=\langle F_u^2+F_d^2\rangle_\beta$. The derivatives $\dot F_i=\ii[H_m,F_i]$
sample velocities with the weights in Eq.~(\ref{eq:thermal}).
Wick pairing~\cite{sm} gives the subtraction that isolates their
covariance,
\begin{align}
 \Delta D_7&=-8\epsilon J^4 C_0^{\rm A},\nonumber\\
 \mathcal D_9&=\Delta D_9-(16J^2+\epsilon^2+3L)\Delta D_7
 \nonumber\\
 &=-80\epsilon J^4\langle\dot F_u\dot F_d\rangle_\beta^{\rm A}.
 \label{eq:velocity}
\end{align}

With known local spectra, a single gated spectrum
of one fixed sample determines both covariances
[Eq.~(\ref{eq:unique})]. Comparing opposite gates gives
$D_7=2\epsilon J^4(L-2C_0)$~\cite{sm}. At $C_0=0$, let $D_9^{\rm ref}$ be the
value calculated with the same local spectra and zero
cross spectrum. Since $C_1=0$, Eq.~(\ref{eq:order}) gives
$D_9-D_9^{\rm ref}=-40\epsilon J^4 C_2$.

For $j=1,2$ we have $X_j=\langle Q_0Q_j\rangle_\beta>0$
and $Y_j=\langle p_0p_j\rangle_\beta<0$. As the temperature
$T_{\rm m}$ rises, $X_1/X_2$ strictly decreases and $Y_1/Y_2$
strictly increases. Thus $\Delta D_7$ has
a unique zero at $0<T_{\rm m}^*<\infty$ if and only if
\begin{equation}
 \frac{(D^{-1})_{01}}{(D^{-1})_{02}}
 <\eta<\frac{X_1(0)}{X_2(0)} .
 \label{eq:interval}
\end{equation}
The endpoints are the classical and zero-temperature
ratios. In the Matsubara sum for $X_j$, the ratio of
terms $G_2/G_1$ decreases with squared frequency $x$,
where $G_j=[(D+xI)^{-1}]_{0j}$. The extra weight $x$ in $-Y_j$
removes the static term and favors the nearer site.
Hence $Y_1/Y_2>X_1/X_2$. Monotonicity holds for unequal
masses and springs if all paths from 0 to 2 pass through 1.
A bypass can give multiple zeros~\cite{sm}.

At $T_{\rm m}^*$ the displacements balance, $X_1-\eta X_2=0$,
while $Y_1-\eta Y_2<0$. The forces are independent at equal
times, but their derivatives anticorrelate in A. A short
delay reveals this correlation,
$\Rea C^{\rm A}(t)=-C_2^{\rm A}t^2/2+O(t^4)>0$ for small $t>0$.
The visibility curves separate at fourth order,
$\ln(V_{ud}^{\rm A}/V_{ud}^{\rm B})=\Delta D_9\,t^4/(480\epsilon J^4)+O(t^6)$.
The gated spectra first differ at order nine~\cite{sm}.

At $\eta=9/4$ the zero in Fig.~\ref{fig:spring} survives independent
$3\%$ changes in all spring and pinning stiffnesses~\cite{sm}.
Conditional forces on three trapped-ion modes~\cite{sun}
could test the three-site prediction~\cite{sm}.

\lead{Local Ramsey readout}We encode the electron as a
spin flip and prepare $(\ket{\emptyset}+\ket{c_0})/\sqrt2$~\cite{circuitread,ramsey}.
The vacuum $\ket{\emptyset}$ supplies the reference in Eq.~(\ref{eq:amp})
without an ancilla. For electrons a decoupled orbital can
hold the charge~\cite{sm}. A source rotation at phase $\phi$ gives
excited fraction $(1+R_v^\phi)/2$. The Ramsey quadrature
and its change on gating are
\begin{equation}
 R_v^\phi=\Rea[e^{-\ii\phi}A_v(t)],\qquad
 W_\phi=R_{+\epsilon}^\phi-R_0^\phi .
 \label{eq:ramsey}
\end{equation}
At $T_{\rm m}^*$ the velocity covariance sets the initial sign,
$\Delta R_{+\epsilon}^{\pi/2}=-\Delta D_9\,t^9/(2\cdot9!)+O(t^{11})$.
By $Jt=3$ the signal has reversed sign. The contrast
$\Delta R_{+3J}^{\pi/2}\simeq+9.33\times10^{-3}$ is twice the difference
in excited fractions [Fig.~\ref{fig:spring}(c)]~\cite{sm}.

Site occupations sum over vibrational final states. For a
bounded vacuum bath with known local spectra, two full
source occupation traces at distinct gates fix the real
cross spectrum~\cite{sm}. At $Jt=6$ two four-mode baths match
in source occupation at $v=0,\pm3J$ but differ in a Ramsey
quadrature at both nonzero gates. Finite readings of both
observables generally leave the variance of $\nu_-/d_0$ undetermined
(Secs.~S4\,D and S5 of Ref.~\cite{sm}). In state-transfer chains~\cite{transferchain}
of fixed bandwidth, the signal can fall rapidly with chain
length at fixed time~\cite{sm}.

\lead{Superconducting circuit diagnostics}We model the
ten-transmon diamond array~\cite{array} with measured site
lifetimes and two separately demonstrated operations,
conditional forces and storage-mode exchange~\cite{force,beam,graaf}.
Hopping stays on throughout the Ramsey evolution.

In Fig.~\ref{fig:geometry}(c), varying the phase $\theta$ in
$F_d=g(e^{\ii\theta}b_d^\dagger+e^{-\ii\theta}b_d)$ connects the two real
endpoints covered by Eq.~(\ref{eq:unique}). Along the scan we use
$\nu_-=\nu_{uu}+\nu_{dd}-2\Rea\nu_{ud}$. For a direct link $J$,
$r=\cos\theta$ sets the mean of $\nu_-/d_0$ to $J(2-r)$, also
attainable with real couplings~\cite{sm}.
For two links it sets the variance to $J^2(1-r)/2$.

With loss, twice the source--vacuum coherence replaces
$A_v$ in Eq.~(\ref{eq:ramsey})~\cite{sm}. The probability of reporting an excitation
is $a_v=\alpha+\mathcal V(1+R_v^\phi)/2$ for offset $\alpha$ and
slope $\mathcal V$. At $Jt=6$, the predicted endpoint difference
$\delta_v=\delta_v(1)$ is about three percentage points at $+3J$,
with $|\delta_0|\sim10^{-3}$ from nonuniform loss [Fig.~\ref{fig:device}(a),(b)]. For absolute bias below
$0.002$ in each $\delta_{+3J}\pm\delta_0$, $2.2\times10^5$ interleaved trials test
$\delta_{+3J}>|\delta_0|$ with false positive and miss rates below
$5\%$~\cite{sm}.
Each bridge, the empty branch and the disconnected link
require separate checks.

In Fig.~\ref{fig:device}(c) the gate difference $a_+-a_0=\mathcal V W_\phi/2$
rises strictly with $r$ under the modeled loss, fixing $r$
after calibration~\cite{sm}. As $r$ grows, $V_{ud}(\pi/J)$ falls for
one link and rises for two. Direct exchange shifts weight
from $3J$ to $J$, tripling the displacement per unit force.
With a mediator, weight shifts to $2J$, which completes
a full cycle, giving $-\ln V_{ud}(\pi/J)=10(g/J)^2(1-r)/9$.
The black point shows $V_{ud}$ inferred from simulated counts.

\lead{Conclusions}Electronic interference governs whether a
local probe can access the spatial bath correlations controlling
path coherence and revivals. In an Aharonov--Bohm cage, a static
gate switches interarm transfer on and off at fixed hopping and
flux. The ungated spectrum furnishes an in situ local baseline,
while one gated spectrum fixes the cross spectrum and full
two-arm pure-dephasing visibility, resolving velocity
correlations even when equal-time forces are independent, as
testable in trapped-ion simulators~\cite{sun}.

In quantum processors, the gate lets us probe correlations
between storage modes without measuring them directly. Detuning
the source itself [Eq.~(\ref{eq:gate})] lets one superconducting
qubit serve as source, gate and ancilla-free Ramsey
probe~\cite{sm}, diagnosing correlated noise and parasitic
exchange among high-$Q$ bosonic memories without dedicated
readout resonators that introduce Purcell loss. In extended
caged arrays, flat-band confinement keeps the probe localized
against signal dilution and distant crosstalk while hub gates
selectively address target plaquettes.

\begin{samepage}
More broadly, $G_{ud}(z)\equiv0$ identifies from $T$ alone where
destructive interference in flat-band lattices, quantum-dot
rings or single-molecule junctions hides shared vibrations from
local tunneling spectra, and which static potentials unlock them
even in anharmonic baths. Equation~(\ref{eq:unique}) further
turns coherence revivals into a test of the linear harmonic-bath
description: at fixed temperature and local force spectra, even
a single revival departing from the gated-spectrum prediction
beyond experimental and reconstruction uncertainties signals a
breakdown of that description, pointing to anharmonicity,
nonlinear coupling or non-Gaussian bath fluctuations.
\par
\end{samepage}

\lead{Acknowledgments}This work is supported by the National Natural
Science Foundation of China (Grant No.~12441502) and the Beijing
Institute of Technology Research Fund Program under Grant No.~2024CX01015.

\lead{Data availability}The reproduction package contains numerical
data, code and verification procedures. The Supplemental
Material~\cite{sm} identifies the device inputs.

\lead{AI Use Disclosure}We thank 6.3astra for assistance with the
literature review, the derivation of our main theoretical results
and the preparation of Fig.~\ref{fig:geometry}. GPT assisted in
deriving Eq.~(\ref{eq:gate}). We thank 6.3astra and Gemini-carbon
for helping us edit the manuscript and check the results.
The authors have verified all numerical results and theoretical
derivations.
\bibliography{letter}
\end{document}


\title{Supplemental Material for\texorpdfstring{\\}{ }Hiding and Revealing Spatial Bath Correlations\texorpdfstring{\\}{ }in Local Spectra via Quantum Interference}
\hypersetup{pdftitle={Supplemental Material for Hiding and Revealing Spatial Bath Correlations in Local Spectra via Quantum Interference}}
\author{Luofei Wang}
\author{Ziheng Zhang}
\author{Zhang-Qi Yin}
\email[Corresponding author\enspace]{zqyin@bit.edu.cn}
\affiliation{School of Physics, Beijing Institute of Technology, Beijing 100081, China}
\hypersetup{pdfauthor={Luofei Wang, Ziheng Zhang, and Zhang-Qi Yin}}
\maketitle

\noindent
The Letter concerns the energy change on adding one particle.
Section~\ref{sec:reduction} proves the electronic criterion and
the inverse result for equilibrium correlations, including
continuous spectra. Section~\ref{sec:arm} relates the spectrum to
two-arm coherence. Section~\ref{sec:sum} gives the moment
identities and the thermal spring-chain prediction. Section~\ref{sec:network}
derives the constructive inverse for bounded bands and the
exchange examples. Sections~\ref{sec:ramsey}--\ref{sec:hardware}
cover the Ramsey observable, finite data, the four-mode example
and the proposed diagnostics in a superconducting array. Sections~\ref{sec:pop}
and~\ref{sec:checks} give the population inverse, its assumptions and numerical checks.
For force reversal A denotes the original sign and B the reversed
sign. In the exchange models these are $r=1,-1$, respectively.
In the separate reproduction package, the primary files for
Figs.~2--4 of the Letter are in
\code{repro/interference/}.

\ssec{Two electronic channels at half flux}\label{sec:reduction}

We first treat an electron-free vibrational vacuum, with energies
measured from that vacuum. Section~\ref{sec:equilibrium} gives
the thermal generalization. A uniform shift
of every electronic site can be removed by subtracting the first
moment of each normalized source spectrum. A shift of a particular
site relative to the source cannot be removed this way. Write $P_j$
for the electronic projector at site $j$, tensored with the
vibrational identity when required. The initial state is
$w=\ket{c_0}\otimes\ket0$, with $H_m\ket0=0$. For an open chain we
require a complete unmarked diamond on either side of the marked
diamond. A periodic chain with at least three cells gives the same
local reduction. In the gauge used throughout,
\begin{equation}
 T=-J\sum_j\left[
  \ket{c_j}(\bra{u_j}+\bra{d_j})+
  (\ket{u_j}-\ket{d_j})\bra{c_{j+1}}+\hc\right].
 \label{eq:hop}
\end{equation}
Only $u=u_0$ and $d=d_0$ couple to the marker, with no additional
electronic hopping, scalar potentials or couplings to the outer
bridges. The single-particle Hamiltonian is $H_s=B+s\epsilon\Pi$,
where $B=T+H_m+P_uF_u+P_dF_d$ and $\Pi=P_{c_1}$.
We assume self-adjoint dynamics and, for moment formulas, existence
of the indicated products on the initial state. In the linear models
with bounded mode frequencies the finite-particle core suffices.
Section~\ref{sec:inject} does not require high moments.

Put $s_j=(u_j+d_j)/\sqrt2$ and $a_j=(u_j-d_j)/\sqrt2$ in orbital
notation. The free cages consist of $(a_{j-1},c_j,s_j)$ with
matrix elements $-\sqrt2J$ along the two bonds~\cite{cages,disorder}.
Both local forces act within the union of the cages centered at $c_0,c_1$.
Take $e_L=a_{-1}=(u_{-1}-d_{-1})/\sqrt2$ and
$e_R=s_1=(u_1+d_1)/\sqrt2$. The relative minus sign on the left
follows from the dashed lower right bond of each diamond in
Fig.~1(a) of the Letter. Neither orbital couples to the outer hub.
Put $h_\pm=(c_0\pm c_1)/\sqrt2$ and $e_\pm=(e_L\pm e_R)/\sqrt2$.
In the order $(u,h_+,e_+)$ and $(d,h_-,e_-)$, the blocks are
\begin{equation}
 B_i=\begin{pmatrix}
  H_m+F_i&-\sqrt2J&0\\
  -\sqrt2J&H_m&-\sqrt2J\\
  0&-\sqrt2J&H_m
 \end{pmatrix},\qquad B=B_u\oplus B_d,\qquad
 \Pi\big|_{h_+,h_-}=\tfrac12\begin{pmatrix}1&-1\\-1&1\end{pmatrix}.
 \label{eq:blocks}
\end{equation}
This direct sum is in the electronic label. The two forces need not
act on distinct Hilbert spaces. If $\mu_i$ denotes the spectral
measure of $B_i$ at its middle orbital in the vacuum, then for
every bounded Borel function $f$,
\begin{equation}
 \bra w f(B)\ket w=\tfrac12\int f(E)\,[\dd\mu_u(E)+\dd\mu_d(E)] .
 \label{eq:blind}
\end{equation}
Thus equality holds for complete ungated spectra, even without any
hypothesis that moments specify a measure uniquely. A sufficient
matching condition is unitary equivalence, separately for each
bridge, of the pairs $(H_m,F_i)$ by a vacuum-preserving unitary.
The same unitary need not work for both. Matching two scalar local
force spectra need not imply this condition for nonlinear markers.

Let $\xi_i(t)$ be the marker vector on the middle orbital after
evolution under $B_i$ from the middle vacuum state. At $s=0$,
\begin{equation}
 A_0(t)=\tfrac12\bra0(\xi_u+\xi_d),\quad
 p_0^0(t)=\tfrac14\norm{\xi_u+\xi_d}^2,\quad
 p_1^0(t)=\tfrac14\norm{\xi_u-\xi_d}^2 .
 \label{eq:which}
\end{equation}
Here $p_j^s(t)=\norm{P_{c_j}e^{-\ii H_s t}w}^2$.
The sum of the two hub probabilities loses the overlap
$\Rea\langle\xi_u|\xi_d\rangle$. Either probability alone can retain
it. For direct exchange at $Jt=6$, A and B yield $p_0^0=0.780116$
and $0.782516$, respectively, but the common sum is $0.783131$.
The coherent return amplitude and a population with unobserved
vibrations therefore test different quantities.

\subsection{A graph criterion for hiding correlations}\label{sec:graph}

Let $T$ be a finite real symmetric hopping matrix, including any site
energies, $G(z)=(zI-T)^{-1}$, and $c,u,d,h$ initially distinct.
We use $c,h$ for the source and gate sites $c_0,c_1$ of the Letter. Assume
$G_{cu}$ and $G_{dc}$ are not identically zero as functions of $z$.
For the electronic zero-transfer problem see
Refs.~\cite{zero,zeromixed}. Call two preparations separately matched if for each $i=u,d$ there
is a unitary intertwining $(H_m,F_i)$ with $(H_m',F_i')$ and taking
one vacuum to the other. The two unitaries may differ. The vacuum
spectrum at $c$ agrees for \emph{all} separately matched pairs
if and only if $G_{ud}\equiv0$. This statement is still true if we
restrict the test pairs to commuting forces with the same joint
equal-time law.

To prove sufficiency, expand $G_{ud}$ at infinity. The subspaces
$\mathcal K_i=\operatorname{span}\{T^j\ket i:j\ge0\}$ are orthogonal
since $\bra u T^{j+k}\ket d=0$. Each reduces $T$ and both force
projectors. On $\mathcal K_i$ only $F_i$ acts. On the orthogonal
complement neither force acts. Intertwining on each summand gives
identical source spectral measures. On an $n$-site graph it
suffices to test $0\le j+k<n$ by the characteristic equation.

Conversely, use $H_m=b^\dagger K b$ with
$K=\Omega\left(\begin{smallmatrix}2&1\\1&2\end{smallmatrix}\right)$,
$\Omega>0$, and $F_i=\lambda_i(b_i^\dagger+b_i)$.
The joint force law is a product of two centered Gaussians.
Global oscillator parity intertwines the single lower-bridge
problems at $\lambda_d$ and $-\lambda_d$. The upper problem is
unchanged. For $\operatorname{Im}z\ne0$ define
$\mathcal G(z)=\bra{c,0}(z-T-H_m-\sum_iP_iF_i)^{-1}\ket{c,0}$.
At zero coupling each mixed contribution creates a quantum on one
bridge and annihilates it on the other. The symmetric and
antisymmetric one-quantum modes have opposite cross weights
$1/2,-1/2$, and the two visit orders give equal products. Thus
\begin{equation}
 \left.\partial_{\lambda_u}\partial_{\lambda_d}\mathcal G(z)\right|_0
 =G_{cu}(z)G_{dc}(z)
 [G_{ud}(z-3\Omega)-G_{ud}(z-\Omega)] .
 \label{eq:necessity}
\end{equation}
The resolvent expansion near zero coupling is justified by the
relative bound zero of the linear fields with respect to $H_m$.
A decaying rational function with a nonzero period is identically
zero. If $G_{ud}\not\equiv0$, the right side is therefore nonzero
at some $z$, and the spectrum changes under the sign reversal
for arbitrarily weak forces. This necessity argument uses real
electronic hopping. For complex hopping the two visit orders can
interfere.

For $T+vP_h$, the rank-one resolvent formula gives
\begin{equation}
 G_{ud}^{(v)}=G_{ud}+\frac{vG_{uh}G_{hd}}{1-vG_{hh}} .
 \label{eq:choosegate}
\end{equation}
If $G_{ud}\equiv0$, both factors in the numerator must be nonzero
functions to lift this obstruction. One must also check whether
the source still reaches both bridges after gating.

\paragraph{Detuning the source.}
The source itself always passes these tests. Set $h=c$ in
Eq.~(\ref{eq:choosegate}). For $G_{ud}\equiv0$,
\[
 G_{ud}^{(v)}=\frac{vG_{uc}G_{cd}}{1-vG_{cc}},
 \qquad G_{ci}^{(v)}=\frac{G_{ci}}{1-vG_{cc}}\quad (i=u,d).
\]
Since the source reaches both sites, $G_{uc}G_{cd}$ is not
identically zero. Every $v\ne0$ restores transfer. Moreover
$(1-vG_{cc})^{-1}=1+O(z^{-1})$ at infinity, so the leading
orders and coefficients for propagation from $c$ to either
site are unchanged. In particular, the equal arrival orders
used in Sec.~\ref{sec:inject} are preserved.

The graph criterion also holds for a bounded real symmetric
hopping operator on a countable lattice. Take closed spans in the
sufficiency proof. In the converse the resolvent still decays at
infinity, ruling out a nonzero period unless $G_{ud}\equiv0$.
In
\code{interference/resolvent.py} the characteristic-equation test
and an explicit one-quantum inverse check Eqs.~(\ref{eq:necessity})
and (\ref{eq:choosegate}) using rational arithmetic. Among 258
four-site tests, 33 have $G_{ud}\equiv0$. The finite tests only
check the formulas.
\subsection{Equilibrium addition and force spectra}\label{sec:equilibrium}

Let $H_m\ket a=E_a\ket a$ and $p_a$ be the initial thermal
probabilities. In the three settings $v=s\epsilon$ with $s=0,\pm1$,
$M_n^s$ below denotes $M_n(s\epsilon)$, and likewise for the
amplitudes and quadratures. The reference branch fixes the energy
origin for each initial vibrational state. The spectrum for adding an electron at the source is
\begin{equation}
 \rho_v(\dd E)=\sum_a p_a\bra{c,a}\delta(E+E_a-H_v)\ket{c,a}\,\dd E,\qquad
 A_v(t)=\int e^{-\ii Et}\rho_v(\dd E).
 \label{eq:thermal_measure}
\end{equation}
Equivalently use a free copy of the vibrations, the vector
$\ket{\Omega}=\sum_a\sqrt{p_a}\ket{a,a}$, and $L_m=H_m\otimes I-I\otimes H_m$,
where the copy is in the energy basis. With the physical
forces on the first copy, put
\begin{equation}
 \mathcal H=T_v+L_m+P_u F_u+P_d F_d,\qquad
 w_\beta=\ket{c,\Omega},\qquad
 A_v(t)=\bra{w_\beta}e^{-\ii\mathcal H t}\ket{w_\beta}.
 \label{eq:double}
\end{equation}
The reference is stationary under $L_m$. Thus the electronic
decomposition and each finite word in the vacuum calculation have
thermal versions with $(H_m,\ket0)$ replaced by $(L_m,\ket{\Omega})$.
Physical oscillator energies remain positive. The doubled generator
measures their change and can have either sign. For general markers
the separate unitary matching on each bridge must preserve the
initial state. At common temperature this follows from intertwining
the free Hamiltonians.

For real linear forces $F_i=\sum_\alpha f_{i\alpha}(a_\alpha^\dagger+a_\alpha)$
on modes of positive frequency $\omega_\alpha$, the equilibrium
mean is zero. With $n_\alpha=(e^{\beta\omega_\alpha}-1)^{-1}$,
\begin{align}
 C_{ij}(t)&=\langle F_i(t)F_j(0)\rangle_\beta
       =\int e^{-\ii\omega t}\,\nu_{ij}(\dd\omega),\nonumber\\
 \nu_{ij}&=\sum_\alpha f_{i\alpha}f_{j\alpha}
  [(n_\alpha+1)\delta_{\omega_\alpha}+n_\alpha\delta_{-\omega_\alpha}],
 \qquad C_k=\int\omega^k\,\nu_{ud}(\dd\omega).
 \label{eq:signed}
\end{align}
Here $\delta_a$ denotes a point mass. A doubled vacuum with
energies $\omega_\alpha,-\omega_\alpha$ and force coefficients
$f_{i\alpha}\sqrt{n_\alpha+1},f_{i\alpha}\sqrt{n_\alpha}$ has the
same contractions and hence the same Gaussian averages. The cross
measure is real and symmetric in the site indices. The imaginary
part of its Fourier transform need not vanish. Complex force
profiles are treated separately in the exchange examples.

We allow a continuum in Eq.~(\ref{eq:signed}). We assume finite
force variances, thermal detailed balance or vacuum support at
nonnegative frequencies, and well-defined dynamics for the free
and linearly displaced baths. Gapped, bounded phonon bands with
square-integrable profiles satisfy these conditions. The spectral
matrix is positive semidefinite as a measure. In particular
$\|\nu_{ud}\|_{\rm TV}\le\sqrt{C_{uu}(0)C_{dd}(0)}$, so all
$C_{ij}(t)$ are continuous. We use a stationary thermal
representation or the convergent Gaussian expansion below.
No trace-class Gibbs operator on an infinite lattice is required.
Equality of the two autocorrelations in A and B is sufficient for
the ungated comparison. Each block then involves just one Gaussian
process, with identical contractions in A and B~\cite{tamascelli}.
The two bridges within a sample can have different local spectra.

\subsection{When one return determines the cross spectrum}\label{sec:inject}

Let $c$ have nonzero real hoppings to $u$ and $d$, and let $T_v$
be a finite real symmetric matrix. Only $u,d$ carry forces.
Fix the two autocorrelations in Eq.~(\ref{eq:signed}) across
samples. Write $\Delta C=C_{ud}^{\rm A}-C_{ud}^{\rm B}$ and
let $m$ be the least $j$ for which $(T_v^j)_{ud}\ne0$.
If $m$ is finite, equality of the complex returns on an interval
$0<t<t_0$ implies equality of the two cross measures. Their equality
also implies equality of all returns, by Gaussian contraction.
If no such $m$ exists, the orthogonal-subspace argument applies.
The criterion for blindness to \emph{all} pairs in
Sec.~\ref{sec:graph} needs only $G_{cu},G_{cd}\not\equiv0$.
For individual pairs we first prove the result for adjacent
sites and then relax this assumption.

\paragraph{Interpolating the physical correlations.}
Use independent copies of A and B and set
$F_i^\alpha=\sqrt{\alpha}F_i^{\rm A}+\sqrt{1-\alpha}F_i^{\rm B}$
for $0\le\alpha\le1$. This linearly interpolates the entire
matrix of correlations while fixing both autocorrelations. Let
$U_\alpha(t)$ be the propagator in Eq.~(\ref{eq:double}) on this
product space, and use $\mathcal I[f]=\int_0^1 f_\alpha\,\dd\alpha$.
An exact identity is
\begin{align}
 \Delta A_v(t)&=-2\int_0^t\Delta C(s)\,\mathcal I[B_\alpha(t-s,s)]\,\dd s ,
 \label{eq:pairvariation}\\
 B_\alpha(x,s)&=\int_0^x
 \bra{w_\beta}U_\alpha(x-y)P_uU_\alpha(s)P_dU_\alpha(y)
                   \ket{w_\beta}\,\dd y .
 \label{eq:connector}
\end{align}
In the interaction picture of $T_v+L_m$, expand the expectation
in ordered field insertions, as in Gaussian perturbation
bounds~\cite{mascherpa,liulu}. The $2p$-insertion sum is bounded
by $(2Ct^2)^p/p!$ with $C=\max_i C_{ii}(0)$, since there are
$2^{2p}$ choices of sites and $(2p-1)!!$ pairings. Differentiating
a product of $p$ contractions selects one pair. The differentiated
sum is still absolutely and locally uniformly convergent, with at
most an extra factor $2p$ in this bound. Only pairs on different
bridges contribute. Fix their earlier time $y$ and separation $s$.
All other insertions, including contractions across the two fixed
times, sum to the full propagators in Eq.~(\ref{eq:connector}) on
the \emph{same} bath. The two removed fields supply
$(-\ii)^2\Delta C(s)$. The reverse ordering gives the same integral
by transposition in the real basis and $y\mapsto x-y$. Integration
over $\alpha$ proves Eq.~(\ref{eq:pairvariation}). Unitarity
also gives $|\Delta A_v(t)|\le2\int_0^t(t-s)|\Delta C(s)|\,\dd s$.

\paragraph{The short bridge-to-bridge propagator.}
Put $Z_\alpha(s)=\bra u U_\alpha(s)\ket d$, a bath operator.
Uniformly in $\alpha$ for the norm bound, and strongly at each
$\alpha$ for the limit,
\begin{equation}
 \|Z_\alpha(s)\|\le c_1 s^m,\qquad
 s^{-m}Z_\alpha(s)\longrightarrow
    \frac{(-\ii)^m}{m!}(T_v^m)_{ud}\,I\qquad(s\downarrow0).
 \label{eq:Z}
\end{equation}
To include electronic path cancellations, split the electronic
space into $u,d$ and the unmarked complement $Q$. In this
paragraph write $T'=T_v$. Keep all three diagonal blocks of
$\mathcal H$ in the unperturbed dynamics, including both forces.
Expand only the bounded interblock hopping. For $m=1$ the direct
hop gives the result. Otherwise $T'_{ud}=0$. Between departure
from $d$ and arrival at $u$ on a crossing through $Q$, the
electronic factor is
\begin{equation}
 T'_{uQ}e^{-\ii T'_{QQ}r}T'_{Qd}.
 \label{eq:excursion}
\end{equation}
It multiplies a free bath unitary. Its first power of $r$ is
$m-2$, with coefficient
$(-\ii)^{m-2}(T'^m)_{ud}/(m-2)!$. Indeed the off-diagonal
effective hopping in the two-site Schur complement is
$T'_{uQ}(z-T'_{QQ})^{-1}T'_{Qd}$, and the determinant in
the denominator of the two-site resolvent is $z^2+O(z)$.
Expanding at infinity gives the stated coefficient even when
shorter routes cancel. The two hops through $Q$ integrate
$r^{m-2}$ over $0<y<y+r<s$, giving $s^m/[m(m-1)]$.
Every extra interblock hop costs at least one more power of $s$.
The bounded hopping series has an absolutely summable norm bound,
and the diagonal-block unitaries tend strongly to the identity.
This proves Eq.~(\ref{eq:Z}) without differentiating a free bath
correlation or expanding an unbounded bath Hamiltonian in norm.

\paragraph{Removing the end segments.}
Let $X_i(t)=\bra i U_\alpha(t)\ket{w_\beta}$ be a bath column.
In the real representation the two end factors of
Eq.~(\ref{eq:connector}) are $X_u(x-y)^T$ and $X_d(y)$.
Each vanishes at zero, with derivative
$X_i'(0)=-\ii T_{ic}\ket{\Omega}$. Each has two continuous
derivatives of bounded norm. Indeed
$\mathcal H w_\beta=T_v\ket c\otimes\ket{\Omega}$ and
$\mathcal H^2w_\beta$ involves only $T_v^2\ket c$ and single
fields $T_{ic}F_i^\alpha\ket{\Omega}$. Finite variance bounds
its norm uniformly. No higher endpoint regularity is needed.

Extend both columns by zero to negative time. In the variable
$x$ their convolution through $Z_\alpha(s)$ is $B_\alpha(x,s)$.
Distribute four derivatives as two on each column. The second
derivative of each extended column is
$X_i'(0)\delta_0+\boldsymbol{1}_{x>0}X_i''(x)$. The convolution
of the two point masses gives a single point mass at $x=0$.
The remaining ordinary kernel is bounded by a constant times
$\|Z_\alpha(s)\|$ on a fixed short interval. Thus
\begin{align}
 \partial_t^4\Delta A_v(t)&=b(t)\Delta C(t)+\int_0^t\mathcal K(t,s)
                                     \Delta C(s)\,\dd s,\nonumber\\
 b(t)&=2T_{cu}T_{dc}\,\mathcal I[\bra{\Omega}Z_\alpha(t)\ket{\Omega}],
 \qquad |\mathcal K(t,s)|\le c_2 s^m .
 \label{eq:volterra}
\end{align}
In particular $b(t)/t^m\to2T_{cu}T_{dc}(-\ii)^m(T_v^m)_{ud}/m!\ne0$
by Eq.~(\ref{eq:Z}) and dominated convergence. If $\Delta A_v=0$
near zero, $f(t)=t^m|\Delta C(t)|$ satisfies
$f(t)\le c_3\int_0^t f(s)\,\dd s$ there. Gronwall's inequality
gives $\Delta C=0$ on a real interval.

\paragraph{From an interval to the entire measure.}
For $-\beta<{\rm Im}\,z<0$ the positive-frequency integral in
Eq.~(\ref{eq:signed}) is exponentially damped. The negative-frequency
part converges by the factor $e^{-\beta\omega}$ relating its
weight to the positive one. At zero temperature the lower half-plane
suffices. The difference is analytic in the common strip and
continuous up to the real boundary. Its zero boundary values on
an open segment permit Schwarz reflection there. The identity
theorem and uniqueness of Fourier transforms of finite measures
give $\Delta\nu=0$. This last step uses equilibrium and does not
imply stable analytic continuation.

If the local spectra are unknown but equal to each other within each
sample, first use the ungated direct sum. Interpolation of the
common local correlator then has two same-site insertions, one
contribution per bridge. Cross-site terms vanish. In
Eq.~(\ref{eq:volterra}) $m=0$ and $b(0)=T_{cu}^2+T_{cd}^2>0$.
The same proof determines the common local measure. One gated
spectrum then fixes the cross measure. Arbitrary unknown unequal
local measures are outside this statement.

\paragraph{More distant sources.}
Suppose the first nonzero $(T_v^j)_{ic}$ occurs at the same
$j=p$ for $i=u,d$. Then $\mathcal H^j w_\beta=T_v^j\ket c
\otimes\ket{\Omega}$ for $0\le j\le p$ since neither force can
act earlier. One further power needs only the finite norms of
$F_i^\alpha\ket{\Omega}$. Thus $X_i^{(j)}(0)=0$ for $j<p$,
$X_i^{(p)}(0)=(-\ii)^p(T_v^p)_{ic}\ket{\Omega}$, and
$X_i^{(p+1)}$ is uniformly bounded. Take $p+1$ derivatives
on each end. In Eq.~(\ref{eq:volterra}) the derivative order
becomes $2p+2$ and the prefactor $2T_{cu}T_{dc}$ becomes
$-2(-1)^p(T_v^p)_{cu}(T_v^p)_{dc}$.
The kernel bound is unchanged, so the same uniqueness proof applies.
Bounded real hopping on a countable lattice suffices throughout
since the electronic series converge in norm. The condition concerns
the leading powers after interference, which can differ from the
geometric distances.

\paragraph{Why a moment assumption matters.}
Let $\mu$ have the lognormal law with $\ln(\omega/\omega_*)$
standard normal for some $\omega_*>0$. Take the two local measures
to be $\mu$ in force units and the two vacuum cross measures to be
$\pm\mu(\dd\omega)\sin[2\pi\ln(\omega/\omega_*)]$. Both spectral
matrices are positive semidefinite and can be realized by two real
channels at each frequency. Every integer cross moment vanishes
by taking the imaginary part of $\exp[(k+2\pi\ii)^2/2]$, a standard
moment-indeterminacy construction~\cite{heyde}. Consequently
all source moments agree even at nonzero gate. The spectra
themselves differ by Eq.~(\ref{eq:volterra}). This example has
finite force variance and finite inverse-frequency integral.

\subsection{The first changed moment and imperfect interference}\label{sec:order}

When the requisite moments exist, take a finite expansion in
Eq.~(\ref{eq:pairvariation}). A term with $a,b,r$ actions of
$\mathcal H$ on the left, middle and right segments and a cross
moment of order $j$ has $n=a+b+r+j+2$. Integration gives
\begin{equation}
 \Delta M_n(v)=2\!\!\sum_{a+b+r+j=n-2}\!\!
 \binom{b+j}{b}\Delta C_j\,
 \mathcal I\!\left[\bra{w_\beta}\mathcal H^a P_u\mathcal H^b P_d
                         \mathcal H^r\ket{w_\beta}\right].
 \label{eq:variation_moment}
\end{equation}
The middle propagator starts at power $m$, and $a,r\ge1$.
For the first unequal $C_k$ this leaves just $a=r=1,b=m,j=k$
at order $4+m+k$. The result is the signed electronic product
in the Letter. Equivalently it follows by expanding the Wick
series to this order. A bounded band suffices for all these
finite differentiations. Under reversal of $F_d$,
$\Delta C_k=2C_k^{\rm A}$. For the distant sources of
Sec.~\ref{sec:inject}, the leading term instead has $a=r=p$.
Hence $n=2+2p+m+k$, with both end hoppings in Eq.~(5) of
the Letter replaced by the corresponding entries of $T_v^p$.

If $G_{ud}\equiv0$ before gating, let $m_1,m_2$ be the first
powers of $T$ joining $u$ to $h$ and $h$ to $d$, respectively.
Equation~(\ref{eq:choosegate}) implies
$m=m_1+m_2+1$ and
$(T_v^m)_{ud}=v(T^{m_1})_{uh}(T^{m_2})_{hd}$ for every $v\ne0$
when both orders exist. For a gate at the source and equal
arrival orders $p$, this gives $m=2p+1$ and a first difference
at $n=4p+3+k$.

\paragraph{Shifting one or both hubs.}
In the cage, take $T_{v_0,v_1}=T+v_0P_{c_0}+v_1P_{c_1}$.
In the $h_\pm$ basis both diagonal shifts are $(v_0+v_1)/2$
and the mixing amplitude is $(v_0-v_1)/2$. Equal shifts
therefore preserve the direct sum for the entire spectrum.
For unequal shifts the first transfer has $m=3$ and
$(T_{v_0,v_1}^3)_{ud}=J^2(v_0-v_1)$. For a first unequal $C_k$,
\[
 \Delta M_{7+k}(v_0,v_1)
 =2J^4(v_0-v_1)\binom{k+3}{3}\Delta C_k .
\]
The two samples have the same mean $v_0$ and agree through
order $6+k$. Centering each spectrum therefore leaves this
difference unchanged. Exchanging the two detunings reverses its
sign. This sign rule concerns the leading difference and need
not extend to a particular finite time. The scripts
\code{transfer_order.py} and \code{remote_source.py} check both
gate positions and the equal-order extension.

\paragraph{Imbalanced bonds.}
If the four bonds on $c,u,h,d,c$ are imbalanced, ungated
transfer can already occur at order two. Nevertheless, for
arbitrary real site energies and nonzero loop bonds, with
$T_{ch}=T_{ud}=0$, subtraction at fixed electronic parameters gives
\begin{equation}
 \Delta[M_{7+k}(v)-M_{7+k}(0)]
 =2vT_{cu}T_{uh}T_{hd}T_{dc}\binom{k+3}{3}\Delta C_k .
 \label{eq:loop}
\end{equation}
All lower such differences vanish. Every surviving term must
visit the gate and both bridges. At four hops the only orders
are the loop and its reverse. Additional visits or potentials
cost another action. This robustness of the leading \emph{difference}
does not restore exact ungated blindness. More generally a
common bounded electronic error $E$ changes either return by
at most $|t|\,\|E\|$ by Duhamel's formula. At a fixed time
an ideal nonzero $|\Delta A_v|$ still exceeds the ungated
leakage if $4|t|\,\|E\|<|\Delta A_v|$, with the same tolerance
on the error at both gates. Neither bound controls changes of
the local force spectra themselves.
\subsection{Path coherence and the local spectrum}
\label{sec:arm}

For spectroscopy the electron starts at $c_0$ and hops.
To test coherence with the same forces, prepare
$(\ket u+\ket d)/\sqrt2$ independently of the thermal bath,
suppress hopping for a time $t$ and recombine the arms with a
variable phase. The fringe visibility is~\cite{purepath}
\[
 V_{ud}(t)=\left|\left\langle
 e^{\ii(H_m+F_d)t}e^{-\ii(H_m+F_u)t}
 \right\rangle_\beta\right| .
\]
Static arm energies contribute only a phase. $V_{ud}$ differs from
the return $A_v$ and the Ramsey detector visibility $\mathcal V$.

\paragraph{From path visibility to the cross spectrum.}
Write $F_-=F_u-F_d$ and $\nu_-=\nu_{uu}+\nu_{dd}-2\nu_{ud}$
using the two-sided measures in Eq.~(\ref{eq:signed}).
Up to a phase and a free rotation, the relative displacement of
mode $\alpha$ is
$\delta_\alpha=(f_{u\alpha}-f_{d\alpha})(1-e^{-\ii\omega_\alpha t})/
\omega_\alpha$. The thermal displacement average has modulus
$\exp[-(n_\alpha+1/2)|\delta_\alpha|^2]$. Multiplication over modes gives
\begin{align*}
 \chi(t)=-\ln V_{ud}(t)
 &=\int_{\mathbb R}\frac{1-\cos(\omega t)}{\omega^2}\,\dd\nu_-(\omega),\\
 \chi''(t)&=\int_{\mathbb R}\cos(\omega t)\,\dd\nu_-(\omega)
 =\Rea\langle F_-(t)F_-(0)\rangle_\beta .
\end{align*}
The first integrand extends to $t^2/2$ at zero frequency and is
bounded by that value. Finite force variances therefore suffice for
positive visibility at every finite time and for both derivatives,
also for a continuum.

The full curve determines the even part $\sigma_-$ of $\nu_-$ by
Fourier uniqueness. At a common inverse temperature $\beta$, detailed
balance fixes the missing weights. For $\omega>0$,
\[
 \dd\nu_-(\omega)=\frac{2\,\dd\sigma_-(\omega)}{1+e^{-\beta\omega}},
 \qquad \dd\nu_-(-\omega)=e^{-\beta\omega}\dd\nu_-(\omega).
\]
The mass at zero is unchanged. The vacuum follows by taking
$\beta\to\infty$. With $\nu_{uu}$ and $\nu_{dd}$ fixed, this gives
$\nu_{ud}=(\nu_{uu}+\nu_{dd}-\nu_-)/2$.
Combining with Sec.~\ref{sec:inject} proves Eq.~(4) of the Letter.
Equality at one hold time would not suffice. Since $\nu_-$ is
positive and the kernel nonnegative, $V_{ud}(t_*)=1$ for $t_*>0$
if and only if $\nu_-$ is concentrated on nonzero multiples
of $2\pi/t_*$. Any continuous component of $\nu_-$ precludes
a perfect revival.

\paragraph{Two links in Fig.~2 of the Letter.}
The modes at $J,2J,3J$ have endpoint amplitudes
$(1,\sqrt2,1)/2$ and $(1,-\sqrt2,1)/2$ in a real basis.
In vacuum, $\nu_-^{\rm A}=2g^2\delta_{2J}$ and
$\nu_-^{\rm B}=g^2(\delta_J+\delta_{3J})$. With $x=Jt$,
\[
 \chi_{\rm A}=(g/J)^2\sin^2 x,\qquad
 \chi_{\rm B}=(g/J)^2\left[1-\cos x+\frac{1-\cos(3x)}9\right].
\]
At $x=\pi$ the mode in A completes a period while those in B
complete half-integer numbers of periods. For $g=0.64J$ this gives
$1$ and $\exp[-20(g/J)^2/9]\simeq0.402435$. Both visibilities
return to unity at $x=2\pi$.

\paragraph{Spreading the vibrational lines.}
The visibility contrast survives for continuous bands. Redistribute
each point mass of $\nu_-^{\rm A,B}$ arbitrarily within $hJ$ of its
frequency, preserving its weight. To realize both measures with matched
local spectra, couple the two arms with opposite signs in the central
band and equal signs in the two outer bands in A, then reverse $F_d$
in B. Give each arm one quarter of the active difference weight in
each band. This changes the physical bath, independently of the
display broadening of the electronic lines.

Write $V_s(x)=V_{ud}^{s}(x/J)$ for $s={\rm A,B}$ and $q=(g/J)^2$.
Bounding $1-\cos(x\omega/J)$ and $(\omega/J)^2$ separately in
each band gives, for $h=0.1$ and $g=0.64J$,
\begin{align*}
 V_{\rm A}(\pi/2)&\le\exp[-2q(1+\cos(\pi h/2))/(2+h)^2]<0.70,\\
 V_{\rm A}(\pi)&\ge\exp[-2q(1-\cos(\pi h))/(2-h)^2]>0.98,\\
 V_{\rm B}(\pi)&\le\exp\{-q(1+\cos(\pi h))[(1+h)^{-2}+(3+h)^{-2}]\}<0.48 .
\end{align*}
Thus A recovers much of its coherence even when no exact recurrence
is possible.

\paragraph{Neighboring hub with hopping on.}
With hopping restored and the electron initially at $c_0$, the two
discrete samples of Fig.~2 have identical ungated source spectra. Yet at $Jt=3$ the
ungated probabilities $p_1^0$ of occupying $c_1$ are $0.005361$ and
$0.042338$, respectively. Equation~(\ref{eq:which}) explains why the
overlap of the two vibrational vectors affects this probability even
when it drops out of the coherent return. Section~\ref{sec:checks}
describes the independent computations.

\ssec{Selective moments and equilibrium spring networks}\label{sec:sum}
\subsection{General vibrational marker}

Write $D_n=M_n^+-M_n^-$ and $M_n^s=\bra w H_s^n\ket w$.
Let $v_j=\bra{c_1}B^j w$ and $z=(F_u-F_d)\ket0$. The projection in a
word with one gate separates it into two walks. The bipartite graph
requires an even number of hops between hubs, and the two-hop
amplitude is zero at half flux. With $\eta=(F_u^2-F_d^2)\ket0$ this gives
\begin{align}
 v_0=v_1=v_2&=0,\qquad v_3=J^2 z,\qquad
 v_4=J^2(2H_m z+\eta),\label{eq:v}\\
 D_n&=2\epsilon\sum_{a+b=n-1}\langle v_a|v_b\rangle
 \qquad (n\le8).
 \label{eq:word}
\end{align}
An additional action of $H_m$ in $v_4$ can stand on either side of
the final hop. The pure four-hop term vanishes by caging. Every
word with an odd number of gates greater than one needs at least
$3+3+3$ actions. We obtain
\begin{equation}
 D_7=2\epsilon J^4 V,\qquad
 D_8=8\epsilon J^4d_1+4\epsilon J^4\Rea\langle z|\eta\rangle,
 \qquad V=\norm z^2,\quad d_k=\bra z H_m^k\ket z .
\end{equation}
The last inner product vanishes under a common unitary parity
$P$ with $P\ket0=\ket0$, $[P,H_m]=0$ and $PF_iP^\dagger=-F_i$
for $i=u,d$. All centered linear harmonic models here have this
symmetry. If $V=0$, both differences vanish and a normalized
centroid is undefined. Higher moments can still be sensitive unless
the two forces are identical on the dynamically accessible marker states.
For $F_u=F_d$ as operators, the gate is completely inaccessible.

We assume this parity in the second equality of Eq.~(\ref{eq:d9})
and in Eq.~(\ref{eq:local}). Zero mean forces alone do not eliminate
odd force products. Writing $\Delta F^j=F_u^j-F_d^j$, the odd-parity part of $v_5$ is
$8J^4z+J^2(3H_m^2z+\Delta F^3\ket0)$. The coefficient 8 follows from
$T^3=4J^2T$ on the two cages, with the single force after the first
or third hop. For two hops and one force, two actions of $H_m$
can be distributed over the two remaining intervals in three ways.
Including the first three-gate word gives
\begin{align}
 \frac{D_9}{2\epsilon J^4}
 &=\frac{\norm{v_4}^2+2\Rea\langle v_3|v_5\rangle+
       \epsilon^2\norm{v_3}^2}{J^4}\nonumber\\
 &=10d_2+(16J^2+\epsilon^2)V+\norm\eta^2
       +2\Rea\bra z\Delta F^3\ket0 .\label{eq:d9}
\end{align}
For commuting Gaussian forces with common variance $\ell_0$ and covariance
$C_0$, the last two terms sum to $(8\ell_0+2C_0)V$.
Indeed $\norm\eta^2=4(\ell_0^2-C_0^2)$ and
$2\Rea\bra z\Delta F^3\ket0=12\ell_0(\ell_0-C_0)$.
In particular $D_9$ compares second spectral moments exactly for
two such preparations with matched equal-time statistics. The
Gaussian assumption can be dropped for this comparison if the two
fourth-order terms themselves are known to match.

For the ideal half-flux site energies in the Letter and a normalized
spectrum centered at $M_1^s=0$, both signs give
\begin{equation}
 M_1=M_3=0,\quad M_2=4J^2,\quad
 M_4=16J^4+J^2\sum_i\mean{F_i^2},\quad
 M_5=J^2\sum_i\mean{F_iH_mF_i}.
 \label{eq:local}
\end{equation}
At fifth order the bipartite graph forbids a purely electronic
return with five hops. A gate insertion cannot enter before order
seven, and parity eliminates odd force products. The two hops
out and back must visit the same bridge, leaving only $F_i H_m F_i$
between them. Subtracting $M_1^s$ compensates a common offset.
Relative site detunings would introduce other words and require
their own calibration. The gated moments through sixth order
agree with the corresponding passive moments.
For a Hermitian $F=F_u-F_d$ the usual sum rule
$d_1=\mean{[F,[H_m,F]]}/2$ holds~\cite{placzek,sumrule}.
Also $d_2=\mean{\dot F^2}$ with $\dot F=\ii[H_m,F]$.
The intervention selects these sums from a source that never
couples directly to $F$.

\subsection{What lower orders can and cannot determine}

Let $\dd\nu_-(E)=\bra z\delta(E-H_m)\ket z\,\dd E$. Its mass is $V$.
For $V>0$ its centroid and variance are $\E=d_1/V$ and
$\var=d_2/V-\E^2$. Under the parity assumption above,
$\E=D_8/(4D_7)$. For real linear profiles
$2C_1=M_5/J^2-d_1$ by Eq.~(\ref{eq:local}). At finite temperature
the same definitions apply to the signed energy axis using
$L_m$ from Eq.~(\ref{eq:double}) in the spectral projector.

At fixed flux and with access only to the two gate signs, take
$F_d=\pm F_u$ for a single harmonic oscillator. Parity makes every
single-bridge spectrum identical between the choices. The gated
moments through six consequently agree, while the two values of $V$
are $0$ and $4\mean{F_u^2}$. For two nonzero weights one may instead
use two degenerate modes and vary the real overlap of the normalized
coupling vectors. In the direct network below, all individual moments
through seven agree at fixed $g,J$, since $V$ also agrees. The two
endpoints have different $d_1$. In the mediated network all individual
moments through eight agree at fixed $g,J$, while the endpoints have
different $d_2$. The even part at order eight has gate contribution
$\epsilon^2J^4V$ and is also matched.

If $F_d=-F_u$ is known independently, Eq.~(\ref{eq:local}) already gives
$\E=M_5/(M_4-16J^4)$ for $V>0$. As an explicit example take a
frozen unit-variance shift, a vacuum oscillator of energy $J$, or
a sum of vacuum quadratures at $J,3J$ with coefficients $3/5,4/5$.
The upper force has variance $J^2$ in all cases and the lower force
is its negative. Their $M_5/J^5$ values are $0,2,114/25$.
They test the normalization of the sum rules. They do not establish
a need for higher orders.

\subsection{Separating position and velocity for unequal local spectra}\label{sec:thermal_sums}

For a thermal state use Eq.~(\ref{eq:double}) in the vacuum identities
above. For commuting centered Gaussian forces write
$a=\langle F_u^2\rangle_\beta$, $b=\langle F_d^2\rangle_\beta$,
$c=C_0$ and $L=a+b$. Then $V=L-2c$ and
$d_2=\langle(\dot F_u-\dot F_d)^2\rangle_\beta$. The fourth-order
terms in Eq.~(\ref{eq:d9}) are
\begin{align}
 \|\eta\|^2&=3a^2+3b^2-2ab-4c^2,\nonumber\\
 2\Rea\langle z|\Delta F^3|\Omega\rangle
 &=6(a^2+b^2)-6(a+b)c .
 \label{eq:fourth_thermal}
\end{align}
Here $\eta=(F_u^2-F_d^2)\ket{\Omega}$ is the vector of
Eq.~(\ref{eq:v}), distinct from the scalar profile parameter used
below. Since the local spectra in A and B match, $\Delta d_2=-2\Delta C_2$.
For any two such real profiles with $c_{\rm A},c_{\rm B}$,
\begin{align}
 \Delta D_7&=-4\epsilon J^4\Delta C_0,\qquad
 \Delta D_8=-16\epsilon J^4\Delta C_1,\nonumber\\
 \Delta D_9-[16J^2+\epsilon^2+3L+2(c_{\rm A}+c_{\rm B})]\Delta D_7
 &=-40\epsilon J^4\Delta C_2 .
 \label{eq:subtract}
\end{align}
The needed $L$ follows from Eq.~(\ref{eq:local}) and each covariance
from $c=(L-D_7/(2\epsilon J^4))/2$. Under force reversal
$c_{\rm A}+c_{\rm B}=0$. Thus the subtracted $\mathcal D_9$ in the
Letter measures a velocity correlation over the entire temperature
range, including imperfect equal-time matching. The comparison
presumes identical electronic parameters and individually matched
local spectra between samples at each temperature. It does not
compare samples at different temperatures.

\paragraph{Short-time loss of path coherence.}
For matched local spectra the two local terms in
Sec.~\ref{sec:arm} cancel in the logarithmic visibility ratio.
This logarithm and its first derivative vanish at $t=0$. Integrating its second derivative gives
\[
 \ln\frac{V_{ud}^{\rm A}(t)}{V_{ud}^{\rm B}(t)}
 =2\int_0^t(t-\tau)\Rea\Delta C(\tau)\,\dd\tau .
\]
Here $\Delta C(t)=2C^{\rm A}(t)$ under reversal of $F_d$.
Thus a zero of $C^{\rm A}(0)$ removes the term of order $t^2$,
while correlations at nonzero delays still affect the visibility.
For either sample on a bounded band,
$\ln V_{ud}(t)=-Vt^2/2+d_2 t^4/24+O(t^6)$,
where $V=\langle F_-^2\rangle_\beta$. Under reversal of $F_d$,
$\Delta V=\Delta D_7/(2\epsilon J^4)$ and
$\Delta d_2=\mathcal D_9/(20\epsilon J^4)$ by
Eq.~(\ref{eq:subtract}). Hence
\[
 \ln\frac{V_{ud}^{\rm A}(t)}{V_{ud}^{\rm B}(t)}
 =-\frac{\Delta D_7}{4\epsilon J^4}\,t^2
  +\frac{\mathcal D_9}{480\epsilon J^4}\,t^4+O(t^6).
\]
At the spring-chain crossings $\Delta D_7=0$ and
$\mathcal D_9=\Delta D_9>0$, so A has higher visibility at short
times. A short-time expansion alone cannot predict a later revival.

\subsection{A fixed force profile in a thermal spring network}\label{sec:springs}

Let $H_m=(p^T p+Q^TDQ)/2$ in canonical mass-weighted coordinates.
Take a connected network of ordinary positive springs, with enough
pinning that $D$ is positive definite. Its off-diagonal entries
are nonpositive. For infinite networks assume bounded stiffness and a positive gap. With $\Omega_m=\sqrt D$ the covariances are
\cite{anders}
\begin{align}
 X&=\langle QQ^T\rangle_\beta
 =\tfrac12\Omega_m^{-1}\coth(\beta\Omega_m/2)
 =\frac{1}{\beta}\sum_{n\in\mathbb Z}(D+x_n I)^{-1},\nonumber\\
 Y&=\langle pp^T\rangle_\beta=DX,\qquad x_n=(2\pi n/\beta)^2 .
 \label{eq:thermalXY}
\end{align}
These formulas follow by diagonalizing $D$ and expanding the
hyperbolic cotangent in partial fractions. At zero temperature
replace the sum by $\int_{\mathbb R}\dd\xi/(2\pi)$ with $x=\xi^2$.
For $F_i=l_i^T Q$, Eq.~(\ref{eq:signed}) gives
\begin{equation}
 C_0=l_u^TXl_d,\qquad C_1=l_u^Tl_d/2,\qquad
 C_2=l_u^TYl_d=\langle\dot F_u\dot F_d\rangle_\beta .
 \label{eq:springC}
\end{equation}
For $x\ge0$ all entries of $(D+xI)^{-1}$ are positive. To see
this, take $a>\|D\|$ and expand the inverse in the nonnegative
matrix $(aI-D)/(a+x)$. A positive product connects every pair.
For distinct $i,j$, the identity
$D(D+xI)^{-1}=I-x(D+xI)^{-1}$ makes every off-diagonal contribution
to $Y$ negative for $x>0$. Consequently $X_{ij}>0$ and $Y_{ij}<0$
at every finite temperature, including the ground state.
This already yields a gate-dependent signal for two ordinary
local couplings throughout the connected network. As temperature
increases, $Y=\beta^{-1}I+\beta D/12+O(\beta^3)$, and the
off-diagonal momentum response tends to zero.

\paragraph{Why the two cancellation ratios differ.}
Let $X_j=X_{0j}$ and $Y_j=Y_{0j}$. Take three consecutive sites
$0,1,2$ on a chain, or any three distinct sites such that every
path from 0 to 2 passes through 1. Removing site 1 leaves site 2
in a component with principal submatrix $D_R$. Write $h_j=-D_{j1}$
on this component, and $G_j(x)=[(D+xI)^{-1}]_{0j}$. Solving the
resolvent equation there gives
\begin{equation}
 R(x)=\frac{G_2(x)}{G_1(x)}=e_2^T(D_R+xI)^{-1}h,\qquad
 R'(x)=-e_2^T(D_R+xI)^{-2}h<0 .
 \label{eq:ratio}
\end{equation}
Here $e_2$ selects site 2. The vector $h$ is nonnegative and
nonzero. On a chain $h=(-D_{21})e_2$. The strict inequality follows
from positivity of the inverse on the connected component.

Under weights proportional to $G_1(x)$ in Eq.~(\ref{eq:thermalXY}),
$X_2/X_1=\mathbb E[R]$ whereas $Y_2/Y_1=\mathbb E[xR]/\mathbb E[x]$.
All these averages exist since $G_1(x)=O(x^{-2})$. The covariance
of $x$ and $R(x)$ is strictly negative, as follows by averaging
$(x-x')[R(x)-R(x')]/2$ over two independent draws. Thus
\begin{equation}
 \frac1{R(0)}<\frac{X_1}{X_2}<\frac{Y_1}{Y_2},\qquad
 \left.(Y_1-\eta Y_2)\right|_{\eta=X_1/X_2}<0 .
 \label{eq:strict}
\end{equation}
This includes zero temperature. At the opposite limit,
$\beta X\to D^{-1}$ and $X_1/X_2\to1/R(0)$. Only $n\ne0$
contributes to the off-diagonal $Y$, so
$0<Y_2/Y_1\le R((2\pi/\beta)^2)\to0$.

\paragraph{Strict ordering with temperature.}
We prove that $X_1/X_2$ strictly decreases and $Y_1/Y_2$
strictly increases with temperature. The dependence of the
Matsubara weights on temperature matters here. Put
$a=(2\pi/\beta)^2$, $\Theta_0(u)=\sum_{n\in\mathbb Z}e^{-un^2}$
and $\Theta_1(u)=-\Theta_0'(u)$. The Laplace densities of $G_1$
and $R$ are $K(s)=(e^{-sD})_{01}$ and $B(r)=e_2^T e^{-rD_R}h$.
Both are positive for positive arguments, by expanding the
exponentials after a scalar shift of $D$ or $D_R$.
For $Z_0=X_2/X_1$ and $Z_1=Y_2/Y_1$, inserting these integrals
in the sums gives
\[
 Z_b(a)=\int_0^\infty w_a(s) H_a(s)\,\dd s,\qquad
 w_a(s)=\frac{K(s)\Theta_b(as)}{\int_0^\infty K(y)\Theta_b(ay)\,\dd y},
 \qquad H_a(s)=\int_0^\infty B(r)
     \frac{\Theta_b(a(s+r))}{\Theta_b(as)}\,\dd r .
\]
For $b=1$ the common factor $a$ cancels. The integrands are
nonnegative. The gap controls large $s,r$, while $K(s)=O(s)$
and $\Theta_b(u)=O(u^{-b-1/2})$ at zero ensure convergence.

For either $b$, $\ln\Theta_b$ is convex as the logarithm of a
positive sum of exponentials, so $H_a(s)$ increases with $s$.
The logarithmic slope $\phi_b(u)=u(\ln\Theta_b)'(u)$ increases
strictly for $b=0$ and decreases strictly for $b=1$, as shown
below. For $a'>a$, this orders two effects in the same direction.
First, the derivative of the log of the ratio in $H_a$ with
respect to $\ln a$ is $\phi_b(a(s+r))-\phi_b(as)$, so $H_{a'}>H_a$
for $b=0$ and $H_{a'}<H_a$ for $b=1$. Second, the derivative
of $\ln(w_{a'}/w_a)$ with respect to $\ln s$ is
$\phi_b(a's)-\phi_b(as)$. Hence the change in the average of
$H_a$ from replacing $w_a$ by $w_{a'}$, namely
$\operatorname{Cov}_{w_a}(H_a,w_{a'}/w_a)$, has the same sign.
Thus $Z_0$ increases strictly and $Z_1$ decreases strictly.

\paragraph{Logarithmic slopes of the thermal sums.}
The increase of $\phi_0$ is the Jacobi theta inequality of
Ref.~\cite{theta}. We give both signs here. For $u\ge\pi$ let
$L=n^2$ have weights proportional to $n^{2b}e^{-un^2}$,
including unit weight at zero for $b=0$. Then
$\phi_b'(u)=-\mathbb E L+u\operatorname{Var}L$.
For $b=0$, $\mu=\mathbb E L\le2\sum_{n\ge1} n^2 e^{-\pi n}<0.11$
and $\operatorname{Var}L\ge\mu(1-\mu)$, giving $\phi_0'>0$.
For $b=1$, $\mathbb E L\ge1$ and
\[
 u\operatorname{Var}L\le u\mathbb E[(L-1)^2]
 \le u\sum_{n\ge2}n^6 e^{-u(n^2-1)}
 \le \frac{64\pi}{e^{3\pi}-64}<1 .
\]
The last bound uses $n^6\le64^{n-1}$ and $n^2-1\ge3(n-1)$ for
$n\ge2$, so $\phi_1'<0$.

For $0<u<\pi$ put $v=\pi^2/u$. Poisson summation gives
$\Theta_0(u)=\sqrt{\pi/u}\,\Theta_0(v)$ and
$\phi_0(u)=-1/2-\phi_0(v)$, preserving the increase.
Differentiation gives
\[
 \Theta_1(u)=\frac{\sqrt\pi}{2u^{3/2}}A(v),\qquad
 A(v)=1+2\sum_{n\ge1}(1-2w_n)e^{-w_n},\qquad w_n=n^2v .
\]
Here $A>0$ by the first equality. For $v\ge\pi$,
$vA'(v)=2\sum_{n\ge1}w_n(2w_n-3)e^{-w_n}$ is positive and
strictly decreasing since the derivative of $w(2w-3)e^{-w}$ is
$-(2w-1)(w-3)e^{-w}$. Thus $A$ increases and $vA'/A$ decreases.
It follows that $\phi_1(u)=-3/2-vA'(v)/A(v)$ decreases with $u$.

\paragraph{Consequence for a fixed profile.}
Continuity, strict ordering and the endpoint values prove
Eq.~(11) of the Letter. For $\lambda\ne0$ each profile in the open interval gives
exactly one positive finite crossing. Neither endpoint gives one.
Throughout that interval $Y_1/Y_2\ge Y_1(0)/Y_2(0)>X_1(0)/X_2(0)>\eta$,
so $C_2^{\rm A}<0$ at every finite temperature.
At the crossing $C_0=C_1=0$. The two commuting Gaussian forces
are statistically independent at a common instant, with the
same joint law in both samples. Since $C_2^{\rm B}=-C_2^{\rm A}$,
any nonzero gate first distinguishes the two samples at order
nine. Away from the crossing, Eq.~(\ref{eq:subtract}) still
isolates $C_2$.

\paragraph{What changes if there is a bypass?}
On a four-site ring with unit masses let the successive springs
be $(1,1,2,5)$, starting with bond $0,1$, and the pins
$(5,1,5,4)$, in units $J=1$. At $\eta=7/3$, $X_1-\eta X_2$
has signs $-,+,-$ at $2\pi/\beta=1,4,8$, respectively.
To verify the signs, sum $\beta(X_1-\eta X_2)$ in
Eq.~(\ref{eq:thermalXY}) through $|n|=64$ by rational arithmetic.
The partial sums are $-0.001950$, $0.000483$, $-0.000538$ to
the digits shown. The omitted absolute contribution is at most
$36/[64^3(2\pi/\beta)^4]$ since $\|D\|\le18$,
$\|e_1-\eta e_2\|<3$ and
$\|(D+xI)^{-1}-I/x\|\le\|D\|/x^2$ for $x>0$.
There are at least two crossings, numerically at
$0.35136$ and $0.85682$ in $k_{\rm B}T_{\rm m}/J$.
The separation condition concerns the thermal zero alone.
The electronic criterion in Sec.~\ref{sec:inject} applies also
to this bath.

\paragraph{A simple bond stretch is a useful control.}
Let $q=M^{-1/2}Q$ be the physical displacements, with $M$ the
diagonal mass matrix. The unweighted strain $q_1-q_2$ corresponds
to $\eta_{\rm b}=\sqrt{M_{11}/M_{22}}$. Write $K=M^{1/2}DM^{1/2}$
and $k=-K_{12}>0$. In the right subchain $K_R{\bf 1}=k e_2+\kappa_R$,
where $\kappa_R\ge0$ contains the local pinning strengths and
$e_2$ selects site 2. Positivity of $K_R^{-1}$ gives
$\eta_{\rm b}R(0)=k(K_R^{-1})_{22}\le1$. This holds on a
gapped half-line by finite-volume approximation as well.
Since $R(x)<R(0)$ for $x>0$, $X_1-\eta_{\rm b}X_2$ stays positive
at every finite temperature. The crossing requires weighting
the more distant displacement sufficiently strongly. The
electronic visibility criterion applies to either profile.

\paragraph{Continuum and finite-chain checks.}
For Fig.~3 of the Letter set $D_{jj}=5J^2$ and
$D_{j,j+1}=D_{j+1,j}=-2J^2$ on the infinite line. Then
$G_j(x)/G_0(x)=r(x)^{|j|}$ with
$r(x)=(5J^2+x-\sqrt{(5J^2+x)^2-16J^4})/(4J^2)$, so the lower
endpoint is 2. The zero-temperature ratio of $X_1$ to $X_2$
is $2.6345744071$. With $\omega_q^2=J^2(5-4\cos q)$ we integrate
\begin{equation}
 (X_j,Y_j)=\int_{-\pi}^{\pi}\frac{\dd q}{2\pi}
   \cos(jq)\frac{\coth(\beta\omega_q/2)}{2}
          (\omega_q^{-1},\omega_q).
 \label{eq:thermalintegral}
\end{equation}
In Fig.~3(a) the boundary is $X_1/X_2$. The ratio $Y_1/Y_2$
rises from 8.2813 at zero temperature to 35.8253 at $k_{\rm B}T_{\rm m}=J$. In Fig.~3(b) the
correlation coefficient of forces (time derivatives) is $C_0^{\rm A}$
($C_2^{\rm A}$) divided by the product of the respective root-mean-square
values, plotted in percent. For the forces that product is
$\lambda^2[X_0(X_0-2\eta X_1/(1+\eta^2))]^{1/2}$. For the time
derivatives replace $X$ by $Y$. For $\lambda=J^{3/2}$ and $\epsilon=3J$ we find at
the crossings
\[
\begin{array}{c|rrrr}
 \eta & k_{\rm B}T_{\rm m}^*/J & Y_1/Y_2 &
 \Delta D_9/(\epsilon J^8) & 10^3\,\Delta R_{+3J}^{\pi/2}(3/J)\\ \hline
 2.10 & 0.641589 & 18.3260 & 5.77192 & 10.0106\\
 2.25 & 0.442899 & 12.1162 & 5.79626 & 9.3284\\
 2.40 & 0.336867 & 9.9287 & 5.41582 & 8.9053
\end{array}
\]
Doubling the 2048 midpoint nodes changes the reported crossing
temperatures by less than $10^{-12}$ in these units.
The independent script \code{matsubara_check.py} uses
Eq.~(\ref{eq:thermalXY}) on the infinite line. Summing the first
1024 positive frequencies and their partners, it treats the
tail with $G_1-\eta G_2=2/x^2-(20+4\eta)/x^3+O(x^{-4})$.
The remainder is bounded by $9^3\sqrt{1+\eta^2}/x^4$ from the
resolvent identity. At the unrounded numerical roots the two
calculations agree in $C_2$ within $10^{-13}$, and the signs of
$C_0$ are opposite at temperature offsets $\pm 10^{-11}$.

Independently, \code{springs.py} diagonalizes a periodic 64-site
spring matrix. It uses both thermal frequency signs and computes
$M_0$ through $M_9$ by ten-site electronic Hamiltonian powers.
For this check the single-particle vibration space is projected
onto the span of $F,KF,K^2F$, where $F$ contains the two coupling
vectors and $K$ is the signed frequency matrix. This preserves
every contraction $F^T K^j F$ for $j\le5$ by splitting the power
at the middle, leaving at most one intervening $K$. Five is the
largest needed index since two hops and two forces are necessary.
The combined check at 21 points agrees with the infinite-chain
results within $2\times10^{-12}$ for the scaled moments. At each
crossing the individual moments through eight differ by less than
$10^{-12}$ in units of $J^n$ between the samples. The ring provides a convergence check. Its second path around
the boundary precludes the separation argument of Eq.~(\ref{eq:ratio}). In addition to the 96 nonuniform chains in \code{springs.py},
\code{thermal_order.py} tests the opposite monotonicities on
128 chains and 128 networks with a separating vertex and
nonuniform masses, pins and springs. It also verifies the
rational bounds for the four-site ring and repeats the continuum
integral with adaptive quadrature.

\paragraph{One profile for an entire set of disordered chains.}
For the infinite chain in Fig.~3 fix $\eta=9/4$.
Let $D_0$ be the uniform stiffness above. Vary every spring and
pinning stiffness independently by up to $a=0.03$ of its nominal
value with masses unchanged. Comparing the elastic energies
term by term gives $(1-a)D_0\le D\le(1+a)D_0$ in quadratic forms.
For $p=1/2,1$ put $B=D_0^{-p}$ and $l=(1+a)^{-p}$,
$h=(1-a)^{-p}$. Then $lB\le D^{-p}\le hB$ by inverse order
and the resolvent integral for the inverse square root.
Set $u=e_0$ and $d=e_1-(9/4)e_2$ in vibrational site space.
The norm of $B^{-1/2}D^{-p}B^{-1/2}-(h+l)I/2$ is at most
$(h-l)/2$. Hence $u^TD^{-p}d$ keeps the sign of $u^TBd$ if
\begin{equation}
 \left|\frac{u^TBd}{\sqrt{(u^TBu)(d^TBd)}}\right|
 >\frac{h-l}{h+l}.
 \label{eq:stiffness}
\end{equation}
For $p=1$ the signed ratio is $-1/(4\sqrt{61})$ and the
threshold is $a$. For $p=1/2$ the ratio exceeds $0.017$ and
the threshold is $a/(1+\sqrt{1-a^2})<0.0151$.
For the latter bound expand $\sqrt5 D_0^{-1/2}$ at $J=1$
in powers of $(2/5)(S+S^T)$, with $S$ the lattice shift.
The term of degree $n$ at separation $j$ is
$\binom{2n}{n}\binom{n}{(n+j)/2}/10^n$, interpreted as zero
for inadmissible indices. The norm of the tail after degree
128 is bounded by $5(4/5)^{129}$.
The script \code{profile_bound.py} verifies the inequalities by
rational arithmetic. Thus the low- and high-temperature signs
remain opposite for the same profile in every such chain.
The unique crossing can move in temperature. The bound does not
specify a width for this shift.

\paragraph{A three-mode target for trapped ions.}
Consider an open three-site chain with pinning and spring
constants $J^2$ in mass-weighted coordinates. The diagonal of
$D/J^2$ is $(2,3,2)$ and the nearest-neighbor entries are $-1$.
The mode frequencies are $J,\sqrt2 J,2J$. The interval in
Eq.~(11) of the Letter is $2<\eta<2/(5-3\sqrt2)$.
At $\eta=2.05$ a crossing occurs at $k_{\rm B}T_{\rm m}/J
\simeq0.62236$. In order of increasing frequency the three
mean occupations are $(0.251,0.115,0.042)$.
For $\lambda=J^{3/2}$ the velocity covariance gives
$\mathcal D_9/(\epsilon J^8)\simeq3.612$. The script
\code{thermal_trimer.py} checks this value by Hamiltonian powers.

Sun \textit{et al.} coupled one spin to three motional modes in a
seven-ion chain and demonstrated thermal preparation~\cite{sun}.
One could encode the spring chain in these modes by programming
the effective frequencies and setting the coefficient of
$b_\mu+b_\mu^\dagger$ on bridge $i$ to
$(U^Tl_i)_\mu/\sqrt{2\omega_\mu}$, where the columns of $U$
are the normalized eigenvectors of $D$. This prescription uses
the simulated frequencies to set the thermal occupations.
A test would require two independently controlled forces, each
conditioned on one bridge occupation, and a force-free reference
branch. The native ion dispersion need not match that of the
simulated chain.
\paragraph{Thermal return at finite time.}
Figure~3(c) of the Letter fixes $\eta=2.25$ at the unrounded
crossing $k_{\rm B}T_{\rm m}^*/J=0.442898697879\ldots$.
The ungated contrast vanishes identically. At nonzero gate the
first unequal moment obeys $\Delta M_9(+\epsilon)=\Delta D_9/2$,
since the shortest changed return contains one gate insertion.
Only odd powers contribute to the imaginary part, giving
\[
 \Delta R_{+\epsilon}^{\pi/2}(t)
 =-\frac{\Delta D_9}{2\cdot9!}\,t^9+O(t^{11}) .
\]
The negative sign is fixed by $(-\ii)^9=-\ii$. At $Jt=3$ and
$\epsilon=3J$ the leading term is $-0.472$ to three decimals.
The curve uses the full propagator, whose contrast has already
changed sign by this time. Work in units $J=1$. The
two real channels at $q\in(0,\pi)$ have profiles
\begin{equation}
 U(q)=(1,0),\qquad
 V(q)=\frac{(\cos q-\eta\cos 2q,\,\sin q-\eta\sin 2q)}
                 {\sqrt{1+\eta^2}} .
\end{equation}
For $M$ midpoint nodes use both $+\omega_q$ and $-\omega_q$ with
couplings $(U,\pm V)$ scaled by $\sqrt{(n_q+1)/(2M\omega_q)}$
and $\sqrt{n_q/(2M\omega_q)}$, respectively. The sign of $V$
labels the sample, independently of the frequency sign.
For the resulting diagonal frequency operator $K$ and two force
columns $F$, orthonormalize
$F,KF,\ldots,K^{s-1}F$ by repeated block orthogonalization.
Diagonalize the projection of $K$ into that space. The resulting
$2s$ effective modes preserve all contractions through order $2s-1$.
For $s=7$ use $M=512$, total occupation $N\le6$ and 78 real
symmetric Lanczos steps starting at the source vacuum on the six
electronic orbitals. The spectral quadrature of this tridiagonal
matrix yields the two complex returns. At selected temperatures
we increase $(s,M,N_{\rm max})$ to $(8,1024,7)$ and at the three
crossings to $(9,2048,7)$.

Two error estimates help set the numerical scales. First, the same
marked-pair expansion as in Eq.~(\ref{eq:pairvariation}) without
matching gives
\begin{equation}
 |\delta A(t)|\le\sum_{i,j=u,d}\int_0^t(t-r)|\delta C_{ij}(r)|\,\dd r .
 \label{eq:corerror}
\end{equation}
For the discrete frequency grid and its projection, let $E_k$ be the
entrywise absolute sum of the difference of $F^T T_k(K/3)F$ for the
two representations, where $T_k$ is the Chebyshev polynomial.
The series of $e^{-\ii\omega r}$ on $[-3,3]$ and
$|J_k(3r)|\le(3r/2)^k/k!$ for the Bessel function give the bound
$2t^2\sum_{k\ge0}E_k(3t/2)^k/(k+2)!$. We use the first 61 terms
and $E_k\le4\Tr(F^TF)$ for the tail.

Second, let $P_{\ge l}$ project onto at least $l$ effective quanta,
$B=N_{\rm max}$ and $g_*=\max_i\|F_i\ket{\Omega}\|$ in the projected
representation. Starting at the hub, the norm on the two bridges
is at most $\sqrt2\,t$ since their electronic coupling to the
complement has norm $\sqrt2$. Only the force can cross a number
boundary. Integrating the boundary norm $g_*\sqrt l$ from layer
$l-1$ gives, for $l\ge1$,
\begin{equation}
 \|P_{\ge l}U(t)w_\beta\|\le
 \frac{(g_*t)^l}{\sqrt{l!}}\min\left(1,\frac{\sqrt2\,t}{l+1}\right).
\end{equation}
For $l=1$ use the bridge bound before the first creation. For
$l>1$ integrate each bound separately. Both hold also with an
upper cutoff. Duhamel's formula for the return at the boundary
uses layer $B$ of the truncated evolution and layer $B+1$ of the
full evolution from the other end. Integrating the product of
these bounds with $g_*\sqrt{B+1}$ gives
\begin{equation}
 |A(t)-A_{\le B}(t)|\le
 \frac{(g_*t)^{2B+2}(B+1)!}{(2B+2)!}
 \min\left(1,\frac{2t^2}{(2B+3)(2B+4)}\right),\qquad B\ge1 .
 \label{eq:thermalcut}
\end{equation}

For the largest calculation at the three crossings, the estimates
for projection and occupation cutoff per amplitude at $t=3$ are
below $3.1\times10^{-7}$ and $6.1\times10^{-7}$, respectively.
They refer to the discretized force spectrum. Quadrature in $q$,
floating-point operations and Lanczos convergence are checked
numerically. These tests are separate from the exact sign proof.
In the additional temperature sweep at $t=3$, the maximum change
between the two grid calculations at 15 check points is below $5.3\times10^{-7}$ for
either component of a return or of its difference. At the three
crossings, increasing $s$ from 7 to 9 changes the same quantities
by less than $2.0\times10^{-7}$ on 61 times through $t=3$.
Removing 16 Lanczos steps in each calculation changes the returns
by less than $3\times10^{-12}$. A separate ten-site matrix
exponential at $M=2$, $B=4$ agrees with the six-orbital calculation
for both force signs and three gates within $3\times10^{-12}$.
These convergence runs are recorded in \code{spring_return.csv}.

For the curve and inset, \code{spring_return.py} evaluates 601
times $0\le t\le3$ at both gates with $(s,M,B)=(9,2048,7)$
and 84 Lanczos steps (\code{spring_trace.csv}).
The smallest sampled sine contrast at $v=3$ is
$-1.194\times10^{-6}$ at $t=0.915$. At $t=3$ it is $0.00932844$.
Independently, \code{spring_time_check.py} determines the zero
on a 64-site ring, uses a singular value decomposition of the
one-particle polynomial space at $s=8$, and propagates on ten
electronic sites at $B=7$ by a Chebyshev expansion. The two
calculations agree within $2\times10^{-8}$ per complex amplitude
on this grid and within $10^{-12}$ for the contrast through
$t=1.1$. The numerical ungated contrast is below $10^{-12}$
throughout.

\ssec{The harmonic network and the order of the hidden information}
\label{sec:network}
\subsection{A recursion in local and cross moments}

We give the vacuum construction. Equation~(\ref{eq:signed}) supplies
the signed-frequency version at positive temperature. For a linear
harmonic marker write $H_m=\dd\Gamma(K)$, the
number-conserving second quantization of a positive one-particle
matrix $K$, and $F_i=b^\dagger(f_i)+b(f_i)$.
For real $K,f_i$ let $G_{ij,k}=f_i^T K^k f_j$. Suppose
$G_{uu,k}=G_{dd,k}=\ell_k$ for all $k$, and put
$C_k=G_{ud,k}$. Then $d_k=2(\ell_k-C_k)$.
A useful exact reduction of any word follows from
\begin{equation}
 [H_m,b^\dagger(K^q f_i)]=b^\dagger(K^{q+1}f_i),\qquad
 [b(f_j),b^\dagger(K^q f_i)]=G_{ji,q}.
 \label{eq:contractions}
\end{equation}
Act on the vacuum from the right. A force adds one creation with
label $(i,0)$ or removes an existing creation, multiplying by its
contraction. A marker energy raises one of the existing powers by
one, summed over all choices with multiplicity. Terms ending with
unpaired creations vanish. For each contributing word the contraction
indices sum to the number of marker-energy actions.

With $\bar M_n=(M_n^++M_n^-)/2$, a term in $\bar M_{4+k}$ containing a contraction of index $k$ must
have two hops, two forces, and $k$ marker-energy actions. All the
latter actions lie between the two forces on the same bridge.
The coefficient is $2J^2 \ell_k$. Additional force pairs, hops, or
gates leave only lower powers. Terms without forces are known
electronic contributions. In $D_{7+k}$, the first and last stretches
from source to gate must each contain a force. Otherwise the
unmarked half-flux propagator has zero projection onto the other
hub. A term containing an index $k$ therefore needs exactly four
hops, two forces and one gate. The force pair can be on either
bridge in each direction. The signs combine into $d_k$.
Between the two forces, three ordered events (hop, gate, hop)
separate four slots. Their weak compositions of $k$ give
$\binom{k+3}{3}$. Consequently
\begin{equation}
 \bar M_{4+k}=2J^2\ell_k+R_k^{\rm sym},\qquad
 D_{7+k}=2\epsilon J^4\binom{k+3}{3}d_k+\widetilde R_k^{\rm sym} ,
 \label{eq:recursive}
\end{equation}
where the remainders are obtained by using only contractions of
index below $k$. They can be computed by setting the unknown
contractions to zero in Eq.~(\ref{eq:contractions}). Known $J$ and
$\epsilon$ suffice to start at $k=0$. If the two local spectra are
unequal but separately known, use their individual moments in the
contractions and solve the second equation for the cross moment.

The same counting applies directly to the two spectra recorded
with the gate switched off and on. For $\mathcal Q_n=M_n^+-M_n^0$ one has
\begin{equation}
 M_{4+k}^0=2J^2\ell_k+R_k,\qquad
 \mathcal Q_{7+k}=\epsilon J^4\binom{k+3}{3}d_k+\widetilde R_k .
 \label{eq:onoffinverse}
\end{equation}
The first remainder uses only $a_{j<k}$ by the channel decomposition.
In the second difference all words without a gate cancel. Every
surviving word with two or more gates needs both three-action
end stretches, leaving at most $k-1$ energy actions on the
vibrations. Only a single gate can multiply $d_k$. This gives
half the leading coefficient in $D_{7+k}$ with the same
lower-order requirements. In particular,
\begin{equation}
 \mathcal Q_7=D_7/2,\qquad \mathcal Q_8=D_8/2+\epsilon^2J^4V,\qquad
 \mathcal Q_9=D_9/2+5\epsilon^2J^4d_1 .
 \label{eq:Q}
\end{equation}
The two-gate words at ninth order use $v_3,v_4$ at the ends
in either order, or $v_3$ twice with $H_m$ between the gates.
They contribute $4d_1+d_1$ after removing $\epsilon^2 J^4$.
Thus $\E=(\mathcal Q_8/\mathcal Q_7-\epsilon)/4$ if $V>0$. For matched $d_1$
the ninth-order change is exactly $\Delta D_9/2$.
In \code{onoff_inverse.py} a ten-site integer calculation in
explicit oscillator occupations generates the two spectra's
moments to order 14. The six-orbital contraction recurrence
recovers all 64 pairs $(\ell_k,C_k)$ exactly for $0\le k\le7$ in
eight examples, including degeneracies, noninteger gates and
a $V=0$ case. This inversion uses no negative-gate data.

On a compact frequency interval the moments uniquely determine
the finite real cross measure, by uniform approximation of continuous
functions by polynomials. For unbounded support an additional
determinacy condition is needed for this moment construction.
Section~\ref{sec:inject} treats the full return without that condition. With complex couplings, contractions
can contain unknown imaginary parts at lower orders. No claim of
arbitrary complex cross-spectrum recovery is made. The exact arithmetic
test in \code{ladder.py} takes spectra generated by an explicit
normal-mode calculation and reconstructs $\ell_k,C_k$ for $k=0,\ldots,7$
using the tagged creations. It covers four choices of mode weights
and frequencies, including degeneracies.

\subsection{Distance and phase}

This subsection and the calibrated exchange and device examples
below use the oscillator vacuum. In a thermal exchange network
even spatially separated local quadratures can have a nonzero
equal-time covariance. Then the distance alone need not give
the order of first sensitivity.

For real symmetric $K$, take $f_u=g e_u$ and $f_d=g e^{\ii\theta}e_d$,
where $e_i$ is a site vector. A normal ordering contraction across
the bridges contains $g^2 e^{\pm\ii\theta}(K^q)_{ud}$. If the graph
distance is $\ell$, no such contraction is possible for $q<\ell$.
Even if the phase is complex, every term with fewer than $\ell$
marker actions is phase independent. The first possible phase
dependence of the gate difference is
\begin{equation}
 D_{7+\ell}(\theta)-D_{7+\ell}(\theta+\pi)
 =-8\epsilon J^4g^2\binom{\ell+3}{3}
     \cos\theta\,(K^\ell)_{ud}.
 \label{eq:distance}
\end{equation}
For multiple shortest paths their signed amplitudes add. Cancellation
can delay the onset, and a purely imaginary overlap removes the
displayed real part. This law refers to a vibrational path within
one marked diamond. It does not require motion of the electron
farther down the electronic lattice. A direct integer propagation
with $K/J=3I$ plus the adjacency of a path, $\epsilon=3J$, $g=J$
and $\theta=0$ gives successive differences
$-24,-96,-240,-480,-840,-1344,-2016$ in units $J^{7+\ell}$
for $\ell=0,\ldots,6$. The $\ell=0$ test couples both forces to one mode.

The same argument applies to Sec.~\ref{sec:graph} when
$G_{ud}\equiv0$ and $c,h$ are both directly connected to $u,d$.
For complex coupling vectors, let $C_j=f_u^\dagger K^j f_d$
and require $C_j=0$ for $j<\ell$, including the imaginary part.
Compare the two signs of $F_d$. A surviving word
contains a cross contraction, so it needs at least $\ell$
vibrational actions and a visit to both bridges. An unbroken
electronic stretch from one bridge to the other vanishes since
$\bra u T^j\ket d=0$ for all $j$. A gate must separate visits to
different bridges. At minimum length the two orders are
$c,u,h,d,c$ and the reverse, with a single force on each bridge.
The two orders contribute $C_\ell$ and $C_\ell^*$. Counting the
four slots and both signs of the gate and of $F_d$ gives
\begin{equation}
 \Delta D_{7+\ell}=8\epsilon T_{cu}T_{uh}T_{hd}T_{dc}
 \binom{\ell+3}{3}\Rea C_\ell .
 \label{eq:graphorder}
\end{equation}
The bare $D_n$ can start earlier on a general graph. For example,
\code{graph_test.py} uses
$(T_{cu},T_{cd},T_{hu},T_{hd},T_{ch},T_{uu},T_{dd})=(-2,-1,-2,1,-1,2,-1)$,
with identical tails of lengths $0,1,4,11$ attached to $c,h$.
The two combinations of $c,h$ and their tails decouple. With
$\epsilon=3$, a unit path exchange and unit forces, $D_3=6$
but the first sign-sensitive change is
$-96\binom{\ell+3}{3}$ at $7+\ell$ in all 20 tests.

\subsection{Two explicit networks and an ordinary mechanical realization}

Let the site order for the mediated network be $u,a,d$.
The two one-particle matrices in units of $J$ are
\begin{equation}
 K_{\rm D}/J=\begin{pmatrix}2&1\\1&2\end{pmatrix},\qquad
 K_{\rm M}/J=\begin{pmatrix}
 2&1/\sqrt2&0\\1/\sqrt2&2&1/\sqrt2\\0&1/\sqrt2&2
 \end{pmatrix}.
 \label{eq:networks}
\end{equation}
The energy spectra and weights in Table~\ref{tab:weights} follow by
diagonalization. The single-bridge spectra are matched \emph{within}
each family. They differ between families. For direct exchange a choice of
normal-mode phases gives $f_u/g=(1,1)/\sqrt2$ and
$f_d/g=e^{\ii\theta}(-1,1)/\sqrt2$. In the mediated case they are
$(1,\sqrt2,1)/2$ and $e^{\ii\theta}(1,-\sqrt2,1)/2$.
Rotating $b_d^\dagger$ into the lower force or the last exchange
link gives equivalent descriptions. The relative phase is physical
because the two local force quadratures set phase references.
At equal times the vacuum characteristic function is
$\mean{\exp[\ii(xF_u+yF_d)]}=\exp[-g^2(x^2+y^2)/2]$.
The phase changes the two-time cross function.

\begin{table}[hbt]
\caption{Weights at each energy, normalized to the row's total.
The single-bridge total is $g^2$ and the differential total is $2g^2$.
Here $r=\cos\theta$.}
\label{tab:weights}
\centering
\begin{tabular}{llccccc}
\toprule
Network&Channel&$J$&$2J$&$3J$&Mean$/J$&Variance$/J^2$\\
\midrule
Direct&Single bridge&$1/2$&0&$1/2$&2&1\\
Direct&Difference&$(1+r)/2$&0&$(1-r)/2$&$2-r$&$1-r^2$\\
Mediated&Single bridge&$1/4$&$1/2$&$1/4$&2&$1/2$\\
Mediated&Difference&$(1-r)/4$&$(1+r)/2$&$(1-r)/4$&2&$(1-r)/2$\\
\bottomrule
\end{tabular}
\end{table}

To realize the mediated endpoints with a diagonal mass matrix, write
$H_m=(p^Tp+q^T\Omega^2q-\Tr\Omega)/2$ in normal coordinates, with
$\Omega=J\,\mathrm{diag}(1,2,3)$, and rotate to two local coordinates
\begin{equation}
 Q_u=(q_1+2q_2+\sqrt3 q_3)/\sqrt8,\qquad
 Q_d=(q_1-2q_2+\sqrt3 q_3)/\sqrt8 .
\end{equation}
Their coefficient vectors are orthonormal. Complete them to a real
orthogonal matrix, rotating the momenta in the same way. This preserves
the diagonal kinetic term and gives a positive stiffness matrix.
Taking $F_u=2g\sqrt J Q_u$ and $F_d=\pm2g\sqrt J Q_d$ reproduces the
two sets of normal-mode coefficients. The stiffness can include
signed off-diagonal entries. With independent kinetic coordinates
the cross double commutator vanishes. The differential variances
are nevertheless $0$ and $J^2$, and the static-gate $D_9$
values differ by $40\epsilon J^6 g^2$. The continuous phase sweep
between the endpoints belongs to the programmable oscillator model.

\subsection{Resolution over a finite observation window}\label{sec:window}

For an example of the conditioning of Eqs.~(\ref{eq:recursive}) and~(\ref{eq:onoffinverse}), join
the two ends of a chain of $\ell+1$ oscillators to the two bridges.
Take $\ell\ge1$, diagonal entries $2J$ and successive hoppings
$J\sqrt{j(\ell+1-j)}/\ell$, $1\le j\le\ell$. This is the
spin-$\ell/2$ transfer chain~\cite{transferchain},
$K=2JI+(2J/\ell)S_x$. Its bandwidth is independent of $\ell$.
In the symmetric product of $\ell$ spins one obtains
\begin{equation}
 (e^{-\ii Kt})_{ud}=e^{-2\ii Jt}[-\ii\sin(Jt/\ell)]^\ell,\qquad
 \mu_q(E_j)=w_j(1-qs_j),\quad
 E_j=J(1+2j/\ell),\quad w_j=2^{-\ell}\binom{\ell}{j},\quad s_j=(-1)^{\ell-j}.
\end{equation}
Here $\mu_q$ is the normalized differential measure for lower
force sign $q=\pm1$. The line index $j$ runs from $0$ to $\ell$.
Indeed the two end components of each eigenvector have squared
weight $w_j$ and relative sign $s_j$. The cases $\ell=1,2$ give
Table~\ref{tab:weights}. The finite difference
$\sum_j s_jw_j E_j^k$ vanishes for $k<\ell$ and equals
$\ell!(J/\ell)^\ell$ for $k=\ell$. The two spectra have disjoint
supports. Their mean absolute transport distance (Wasserstein
distance $W_1$) is $2J/\ell$. To see this, sum the absolute
cumulative weight differences
$2^{1-\ell}\binom{\ell-1}{j}$ over the intervals between adjacent
lines and multiply by the spacing. Low moments can thus be
identical while the individual lines alternate.

\paragraph{What does the tenth moment add?}
For the mediated endpoints ($\ell=2$), $\Delta D_{10}=12J\Delta D_9$.
The tenth moment of this pair gives no independent shape parameter.
The next member ($\ell=3$) is different. In units of $J$ the two
normalized measures are
\begin{equation}
 \mu_+=\tfrac14\delta_{1}+\tfrac34\delta_{7/3},\qquad
 \mu_-=\tfrac34\delta_{5/3}+\tfrac14\delta_3 .
\end{equation}
Both have mean 2 and variance $1/3$ but their third central
moments are $-2/9$ and $+2/9$. Each gated electronic spectrum
agrees in moments through order nine. Restoring dimensions gives
$\Delta D_{10}=-(320/9)\epsilon J^7g^2$. The rational calculation
in \code{skewness.py} checks each individual moment before
subtraction and inverts the electronic data by Eq.~(\ref{eq:recursive}).

\paragraph{A limit on electronic measurements.}
We give a bound specifically for reversing the end force. For
other bounds based on changing a bath spectrum see
Ref.~\cite{mascherpa}. Assume the oscillators start in vacuum,
both complex force envelopes have modulus at most $g$, and any
piecewise continuous electronic control is the same under both
hypotheses. No operation measures the modes or changes their
free exchange. For a vacuum-to-vacuum amplitude between normalized
electronic states and a binary electronic probability $p$,
\begin{equation}
 |\Delta A|\le 2g^2\int_0^t\!\!\int_0^t
 |\sin[J(u-v)/\ell]|^\ell\,\dd u\,\dd v
 \le B_\ell(t)=\frac{4(gt)^2}{(\ell+1)(\ell+2)}
 \left(\frac{Jt}{\ell}\right)^\ell,\qquad
 |\Delta p|\le4 B_\ell(t).
 \label{eq:window}
\end{equation}

For the proof, add a second identical independent chain, working
in the oscillator interaction picture. Use the upper mode
$\alpha$ of copy 1 and replace the lower mode by
$\beta_\psi=\cos\psi\,\beta_1+\sin\psi\,\beta_2$.
Here mode labels denote freely evolved annihilators.
The endpoints $\psi=0,\pi$ implement the two signs. At all times
$[\partial_\psi\beta_\psi(u),\beta_\psi^\dagger(v)]=0$, while
$|[\partial_\psi\beta_\psi(u),\alpha^\dagger(v)]|
=\sin\psi\,|\sin[J(u-v)/\ell]|^\ell$.
Split each time step into electronic unitaries and controlled
displacements $1-P_i+P_i\exp[-\ii h F_i(u)]$.
Differentiate this finite product in $\psi$. A lower insertion
commutes with its own displacement. Commute its annihilation
part to the right vacuum and its creation part to the left vacuum.
Only an upper displacement contributes a commutator. Differentiating
the displacement exponential in this commutator supplies the
second step length times a scalar field commutator. The remaining
projectors, unitaries and electronic effect have norms at most one.
Each upper time slice is on just one side of the insertion, so
there is only one contribution per ordered lower--upper pair.
Integrating $\sin\psi$ gives 2. A probability has a forward and a
reverse branch, hence at most four branch choices per pair.

For piecewise constant controls the unitary product formula
converges strongly on these finite-mode systems. Each linear field
has relative bound zero on the common free-energy domain. The
finite-product inequalities pass to the limit by Riemann sums
without differentiating an unbounded limiting propagator.
Piecewise continuous controls follow by step approximation and
the finite mean number bound in Sec.~\ref{sec:faces}. Finally
use $|\sin x|\le |x|$. At $\ell=18$, $g/J=0.64$, $Jt\le6$,
$4B_\ell<1.603\times10^{-9}$. Even for adaptively chosen
experiments, the total variation distance of $n$ binary records
with fresh preparations is at most $4nB_\ell$ by coupling the next two draws maximally at each matched
history. With equal priors
the error exceeds $0.49919$ for $10^6$ trials. This comparison
does not concern joint quantum measurements across trials.
The scripts \code{spectral_limit.py} and \code{window_check.py}
check the finite sums through $\ell=32$ and 32 finite products
using exact coherent-state overlaps, respectively.
\ssec{Which part of the local return does Ramsey interferometry measure?}
\label{sec:ramsey}

\subsection{Coherence between the vacuum and one spin flip}

In a qubit simulator let $\ket{\emptyset}$ denote the state with
all spins down. A Ramsey rotation at the source prepares
$(\ket{\emptyset,0}+\ket{c_0,0})/\sqrt2$. Use the rotating frame
of the preparation pulse, including any calibrated common site
frequency. A local analysis rotation converts the real part of
the coherence, with a selectable phase, into a population
\cite{circuitread,ramsey}. If $\rho_{1,0}$ denotes the
one-excitation to zero-excitation block of the density operator,
put
\begin{equation}
 \mathcal A_s=2\Tr_m\bra{c_0}\rho_{1,0}\ket{\emptyset},\qquad
 R_s^\phi=\Rea(e^{-\ii\phi}\mathcal A_s),\qquad
 W_\phi=R_+^\phi-R_0^\phi,\qquad
 p_{\rm Ram}^s=\tfrac12(1+R_s^\phi).
 \label{eq:ram}
\end{equation}
The phase convention is fixed by a calibration with the source
isolated. Electronic states away from $c_0$ contribute to the
unit background after the final $\pi/2$ rotation. They need not
be discarded. The pulse superposes spin states of the simulator.
For electrons one could conserve total charge by splitting a
single electron between $c_0$ and a reference orbital decoupled
from the cage and the vibrations during evolution. After removing
the known orbital phase, the occupation difference at the two
outputs of a balanced recombiner gives $R_s^\phi$. The formula
for $p_{\rm Ram}^s$ above refers to the qubit rotation.

When the empty branch remains in the oscillator vacuum, its
overlap with an evolved vibrational state selects the vacuum
component. In the closed vacuum model $\mathcal A_s=A_s$, the Fourier
transform of the same source measure used in the moment
calculation. In a lossy array Eq.~(\ref{eq:ram}) still defines the
observed quantity. The lossy coherence must be calculated for
that array.

More generally start with an uncorrelated spin preparation and
a thermal oscillator state $\rho_\beta$. In a closed experiment
with free evolution in the empty branch,
\begin{equation}
 2\bra{c_0}\rho_{1,0}(t)\ket{\emptyset}=
 \bra{c_0}e^{-\ii H_s t}\ket{c_0}\rho_\beta e^{\ii H_m t}.
\end{equation}
The trace is exactly Eq.~(\ref{eq:thermal_measure}). This remains
a statement about a reference coherence. It does not justify
using the vacuum loss model below at positive temperature.
Sections~\ref{sec:four}--\ref{sec:pop} use the vacuum unless
a different preparation is specified.

\subsection{Gate subtraction, force reversal and the analysis phase}

Let the two matched preparations differ by reversing $F_d$.
All ungated amplitude moments coincide. The measured difference is
a real quadrature of the Fourier transform of $\rho_+-\rho_0$,
whose moments are $\mathcal Q_n$ in Eq.~(\ref{eq:onoffinverse}).
A single phase at one time cannot give the full spectra.
Recording both phases $0,\pi/2$ as functions of time gives
the complex returns. Negative times follow by conjugation in
the closed model. For a cross contraction
of lowest index $\ell$ in Sec.~\ref{sec:network}, the first
changed word in a gated amplitude contains exactly one gate.
Consequently, at $n=7+\ell$,
\begin{equation}
 \Delta M_n^+=-\Delta M_n^-=\tfrac12\Delta D_n,\qquad
 \Delta W_\phi=\frac{\Delta D_n}{2n!}\cos(\phi+n\pi/2)t^n+
 \bigo(t^{n+1}) .
 \label{eq:phase}
\end{equation}
The sign follows from $(-\ii)^n$. For the direct and mediated
endpoints with $J=1$, $g=0.64$, $\epsilon=3$, the respective
coefficients of $\Delta W_\phi$ at orders eight and nine are
$-(32/65625)\cos\phi$ and $(8/118125)\sin\phi$.
At $\phi=0$ the mediated contrast first enters at order ten,
although the spectrum changed at order nine.
The ten-site rational calculation in \code{channels.py} checks
the series of the gate differences through order 12.
The displayed terms identify the early-time dependence. At
$Jt=6$ we use the entire evolution.

The control requirements depend on the question. On a single
sample $W_\phi$ uses a fixed phase and two electronic gate
settings. One can also measure
$L_{\rm R}=R_+^0-R_-^0$ and $X_{\rm R}=[L_{\rm R}(r)-L_{\rm R}(-r)]/2$. The latter needs a
second preparation or a reversal of one force. The four
settings used for the endpoint comparison in the Letter
instead test two samples at gates $0,+1$. The role of the
ungated measurement is to check the predicted suppression
on the same system. No scan of a force phase is needed on
an unknown sample.

\subsection{Loss and spatially correlated dephasing}\label{sec:reference}

Use the ten-site rates of Sec.~\ref{sec:hardware}, zero-temperature
amplitude damping, number-conserving dispersion
$\wt H_s=H_s-\chi\sum_{i=u,d}P_i n_i$, and an oscillator vacuum
on the reference branch. The equation for $2\rho_{1,0}$ reduces
to vector evolution from $w$ with
\begin{equation}
 H_{\rm eff}=\wt H_s-\ii\sum_{j=1}^{10}P_j/T_{2,R,j}
              -\ii(\kappa/2)N,\qquad N=\sum_m b_m^\dagger b_m,\qquad
 \mathcal A_s=\bra w e^{-\ii H_{\rm eff}t}\ket w .
 \label{eq:refcond}
\end{equation}
Every recycling term annihilates the reference on the right.
The remaining electronic decay rate is
$(T_{1,j}^{-1}+\gamma_j)/2=T_{2,R,j}^{-1}$. In particular
no survival normalization is applied.

This equation is unchanged if the diagonal dephasing operators
are $L_\nu=\sum_j l_{\nu j}P_j$ with
$\sum_\nu |l_{\nu j}|^2=\gamma_j$. Indeed
$\sum_\nu L_\nu^\dagger L_\nu=\sum_j\gamma_j P_j$, and each
$L_\nu$ still vanishes on $\ket{\emptyset}$. By comparison, the
one-excitation density block retains the recycling terms
$\sum_\nu l_{\nu i}l_{\nu j}^*\rho_{ij}$. Examples in
Sec.~\ref{sec:correlated} quantify the effect on a population
calibration. This invariance assumes Markovian diagonal channels
at fixed rates. It does not cover slow frequency drifts, coherent
crosstalk, nonzero-temperature excitation or correlated relaxation.

\subsection{A finite list of readings does not fix an arbitrary spectral width}
\label{sec:finite_samples}

Fix any finite list $Y$ of source occupations and real or imaginary
parts of the coherent return at specified times and static gates.
Even with exact readings, there are two real harmonic vacuum models
giving the same list, identical local spectra and equal differential
weight and centroid, but different differential variance. Frequencies
can be restricted to any prescribed compact interval of nonzero
length in $(0,\infty)$. The number of modes and the common local
spectrum may depend on the list. This statement allows the two
samples to differ by more than a reversal of one force.

Use two independent modes at each $\omega_j$ with real coupling
vectors $\sqrt{w_j}(1,0)$ and
$\sqrt{w_j}(z_j,\sqrt{1-z_j^2})$. Fix $w_j>0$, $\sum_j w_j=g^2$
and vary $c_j=w_j z_j$ in $|c_j|<w_j$. Impose
$\sum_j c_j=\sum_j\omega_j c_j=0$ so that instantaneous statistics
and the centroid match. The variable part of the normalized
differential variance is $-\sum_j\omega_j^2 c_j/g^2$.

At a fixed background, each derivative $\partial Y_i/\partial c_j$
is the value of a bounded real analytic function $K_i(\omega_j)$
of the trial frequency on the real axis. Indeed, marking one
cross contraction as in Eq.~(\ref{eq:pairvariation}) inserts
$e^{\pm\ii\omega(t_1-t_2)}$ between bounded time limits. For
populations the product has a forward and backward branch
with a bounded electronic projector between them. The same
pairing bound applies with the total contour length. This also
gives a continuous limit of these derivatives when a new mode
is added with vanishing weight.

Among all such interior models with at least two distinct
frequencies choose one attaining the maximum constrained
differential rank $r$ of $Y$. This maximum exists since ranks
are integers bounded by the list length. Choose $r$ independent
outputs. Together with the constraint rows $1,\omega$ their
derivatives have an invertible minor on $r+2$ frequencies.
Interpolate $\omega^2$ at these frequencies by a combination of
the $r+2$ rows. This combination cannot equal $\omega^2$ on
the entire allowed interval. Analyticity would extend the
identity to the whole real line, where the combination grows
at most linearly. Add a new frequency at a mismatch, give it
a small positive weight and zero cross weight, and rescale the
old weights and cross weights together to keep $g^2$ fixed.
Continuity keeps the rank with the additional $\omega^2$ row
at $r+3$. At these fixed new local spectra the constrained
rank of the readings stays $r$ in a neighborhood by maximality.
The constant rank theorem gives a curve of equal readings on
which the variance has nonzero derivative. Two points on it
give the required pair. This result does not apply to a specified
low-dimensional network with a separately proved calibration,
or to observations of derivatives at the origin.
\ssec{Four modes with identical source occupations at three gate settings}\label{sec:four}

\subsection{Choice of observables and parameters}

In this section $J=\hbar=1$, $g=16/25$, $\epsilon=3$ and $t=6$.
Let $X_i=b_i^\dagger+b_i$. In the ordered basis $(+,a,-,b)$ take
\begin{equation}
 K=\begin{pmatrix}2&1\\1&2+\zeta\end{pmatrix}
 \oplus\begin{pmatrix}2&x\\x&2+y\end{pmatrix},\qquad
 F_u=g(X_++X_-)/\sqrt2,\qquad F_d=qg(X_+-X_-)/\sqrt2 .
 \label{eq:four}
\end{equation}
We write $\Delta$ for $q=1$ minus $q=-1$. The two local force
vectors are orthogonal and have norm $g$. Global parity relates
the lower forces separately. The differential vector has squared
norm $2g^2$ and selects the first site of the second block for
$q=1$, of the first block for $q=-1$. Both centroids are 2.
The two variances are $x^2$ and 1. Equation~(\ref{eq:d9}) gives
$\Delta D_9=120g^2(x^2-1)$. A simultaneous reversal of both
forces is a symmetry, so reversing either sign as a control can
only exchange the sample labels in these tests.

The gate index is $s$. For the modes let
$\mathbf v=(\zeta,x,y)$, $\mathbf v_*=(1.20239859,1.86755289,1.61490455)$,
$h=1.2\times10^{-7}$, and $\mathcal B=\mathbf v_*+[-h,h]^3$.
Each block of $K-0.77 I$ is positive by its principal minors
throughout $\mathcal B$. Define
\begin{equation}
 f(\mathbf v)=(\Delta p_0^+,\Delta p_0^-,\Delta p_0^0)^T,\qquad
 L(\mathbf v)=M f(\mathbf v),\qquad M=\begin{pmatrix}-9&10&8\\-1&-14&-13\\-1&-40&-22\end{pmatrix}.
 \label{eq:mix}
\end{equation}
The rows approximately separate the coordinate dependences near
a numerical zero. Only their exact determinant $2026$, maximum
absolute row sum 63 and the bounds below enter the proof.
We prove $L_j$ has the sign of $v_j-v_{*,j}$ on each of the
two faces normal to axis $j$. Continuity and the
Poincar\'e--Miranda theorem~\cite{mawhin} then give a common zero
of $f$ in the interior. We do not require uniqueness.

\begin{figure}[htb]
\centering
\includegraphics[width=\linewidth]{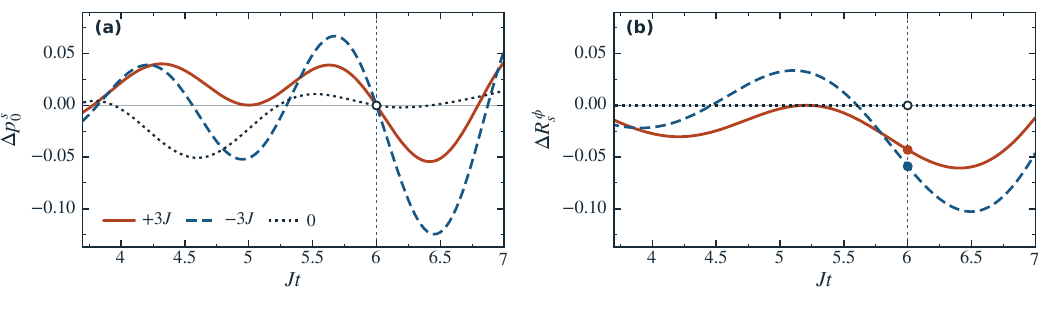}
\caption{The specified three-gate comparison. (a) Differences of
source occupations at the three gates pass through a common
zero at $Jt=6$. (b) The differences of the Ramsey quadratures
at the same gates, with $(\cos\phi,\sin\phi)=(12,5)/13$. Curves
use the numerical approximation specified below. The box argument
proves existence independently of decimal rounding.}
\label{fig:fourmode}
\end{figure}

\subsection{Bounding the corner values in the full Hilbert space}\label{sec:corner}

The calculation in \code{two_pairs.cpp} retains all ten electronic
sites and total oscillator number $N\le22$. Use the orthogonal
basis $\prod_i(b_i^\dagger/\sqrt8)^{n_i}\ket0$ with squared
norm $w_{\bf n}^2=\prod_i n_i!/8^{\sum_i n_i}$.
With these coordinates the force entries have magnitudes $1.28$
for raising and $0.16n_i$ for lowering. All entries are multiples
of $10^{-8}$. The following bound includes the part leaving the
truncation.

For each of 72 steps of duration $\tau=1/12$, interpolate
$u(a)=\sum_{j=0}^{m}v_j a^j$ on $0\le a\le1$, $m=39$, taking
$v_0$ from the previous endpoint. Form
$v_j=-\ii\tau H_{\le22}v_{j-1}/j+e_j$ by truncating each real
and imaginary component toward zero to a multiple of $2^{-69}$
after the integer matrix product. Let
$W=\lceil(20\sum_{\bf n}w_{\bf n}^2)^{1/2}\rceil$, accounting
for real and imaginary parts at ten sites. Then
$\norm{e_j}\le W2^{-69}$. Let $P_\partial$ project onto the two
bridges at $N=22$, and $|v|_\infty$ denote the largest absolute
real or imaginary coordinate. Integrating the residual
$\partial_a u+\ii\tau H_s u$ gives a state error per step at most
\begin{equation}
 mW2^{-69}+
 \frac{7\tau}{2}\sum_{j=0}^{m-1}\frac{\norm{P_\partial v_j}}{j+1}
 +\frac{150\tau W |v_m|_\infty}{m+1}.
 \label{eq:residual}
\end{equation}
Indeed the omitted coupling has norm at most $g\sqrt{23}<7/2$ on
the boundary. On the retained domain the full Hamiltonian has
norm at most $2+3+22(5.49)+6.4<150$, using $\norm K\le5.49$,
$\norm T=2$ and $g(\sqrt{22}+\sqrt{23})<6.4$. This last term
includes leakage from $v_m$. All norms here refer to physical
vectors before rescaling.

For the boundary norms, round $w_{\bf n}$ upward on a $2^{-28}$
grid and the product of this weight with the sum of the absolute
real and imaginary components upward on a $2^{-53}$ grid.
Sum squares and round the square root upward using integers.
The propagator uses signed 128-bit products with overflow traps
and array-size assertions. The final source probability is the
sum of squared moduli with weights $w_{\bf n}^2$. Unitarity
allows addition of the step errors, yielding a state radius
$\eta<1.074\times10^{-10}$ and a probability radius
$\eta_p=\eta(2+\eta)<2.15\times10^{-10}$ over all 54 runs
(eight corners and one further point, three gates and two signs).
The script \code{triple_proof.py} checks the residual records and
inequalities using integers and rational numbers.

\subsection{Extending the signs across each face}\label{sec:faces}

Write a probability as a vacuum expectation along a forward
evolution, the source projector, and the reverse evolution.
The contour length is $T=12$. For the vector $\xi(s)$ propagated
from either end, at distance $s$ one has
\begin{equation}
 \mean{N}_{\xi(s)}^{1/2}\le gs,\qquad
 \norm{N\xi(s)}\le b(s)=gs+g^2s^2 .
 \label{eq:number}
\end{equation}
Here expectations are unnormalized. The number-conserving part
commutes with $N$. The force acts on orthogonal electronic
projectors with single-particle norm $g$, hence
$|\partial_s\mean N|\le2g\sqrt{\mean N}$ and
$\norm{[N,H]\xi}\le g(\sqrt{\mean N}+\sqrt{1+\mean N})$.
The source projector commutes with $N$ and cannot increase
either bound. Integration gives Eq.~(\ref{eq:number}).

For a perturbation of size $d=|\delta\zeta|+|\delta x|+|\delta y|$,
$\norm{\dd\Gamma(\delta K)\xi}\le d\norm{N\xi}$. Expand the
evolution along this contour once about a chosen point. The
remainder has two insertions of $\pm\dd\Gamma(\delta K)$, with
a contractive propagator between them. At distances $u,v$ from
the two ends, Eq.~(\ref{eq:number}) bounds the integrand by
$d^2 b(u)b(v)$. Thus the remainder in a probability after its
linear part has magnitude at most $d^2 R$, with
\begin{equation}
 R=\int_{\substack{u,v\ge0\\u+v\le T}}b(u)b(v)\,\dd u\,\dd v
 =g^2 T^4/24+g^3 T^5/30+g^4 T^6/180<5312 .
 \label{eq:remainder}
\end{equation}
These bounds also hold for every total-number cutoff. One can
take the strong limit from the finite-particle core after the
linear terms have canceled.

At any point on a face, interpolate the four corners with
bilinear weights having that point as their mean. The first
order terms cancel. In either free coordinate the mean square
displacement is at most $h^2$. Thus the weighted mean of $d^2$
is at most $4h^2$. Each component in Eq.~(\ref{eq:mix}) differs
from its interpolated numerical values by at most
$2(63)(\eta_p+4h^2 R)<6.57\times10^{-8}$. Table~\ref{tab:faces}
shows the six margins before this correction. All remain positive.

\begin{table}[hbt]
\caption{Lower bounds on the minimum signed computed value of
$10^8 L_j$ at the four corners of each face. The sign multiplier
is the indicated side. Rounding is downward.}
\label{tab:faces}
\centering
\begin{tabular}{lrrr}
\toprule
Side&$\zeta$ face, $j=1$&$x$ face, $j=2$&$y$ face, $j=3$\\
\midrule
$-1$ &9.61 &12.67 &10.17\\
$+1$ &10.28&12.17 &11.11\\
\bottomrule
\end{tabular}
\end{table}

For the amplitude, the distance to the corner with all coordinates
lowest is at most $6h$ in the same norm. A single insertion gives
an error at most $6h\int_0^6 b(u)\,\dd u$ per amplitude, in addition
to $\eta$. At this corner the computed differences in the
quadrature with $(\cos\phi,\sin\phi)=(12,5)/13$ are $-0.04293375$
and $-0.05885937$ for positive and negative gates. Throughout
$\mathcal B$ we obtain
\begin{equation}
 \Delta R_+^\phi<-0.0428,\quad \Delta R_-^\phi<-0.0588,\quad
 2.487753<\Delta\var<2.487755,\quad 122.2780<\Delta D_9<122.2781 .
\end{equation}
The ungated quadratures agree exactly by Eq.~(\ref{eq:blind}).

\subsection{Independent calculation and a different gate}
The search can be repeated with \code{locate.py}, starting at
$(1.2,1.87,1.62)$ and increasing the total-number cutoff.
A given Fock state has sign $q^{n_++n_a}(-q)^{n_-+n_b}$ under
the symmetry exchanging the two active bridges. This selects
the source hub for even parity and the gated hub for odd parity.
The search propagates one three-orbital block per occupation,
coupled by the force. The proof above uses no such reduction.
For Fig.~\ref{fig:fourmode}, \code{zero_times.py} instead diagonalizes
$K$ and propagates ten sites in normalized oscillator states,
using $\mathbf v=(1.20239858705529,1.86755289227950,1.61490454529221)$.
Increasing the cutoff from 12 to 14 changes the plotted individual
signals by less than $7.5\times10^{-10}$. At cutoff 15, the 54
comparisons of occupations and both amplitude components with
the integer runs differ by less than $1.5\times10^{-12}$. These
are numerical checks. The continuous zero and the gaps follow
from the bounds above.

\paragraph{Changing the gate.}
For the same decimal parameters and time, the extra setting $-J$
gives $\Delta p=-0.2109830660$. Increasing the total cutoff from
15 to 18 changes the individual probabilities and quadratures
by less than $4\times10^{-13}$ in \code{other_gate.py}.
This is a numerical comparison near the common zero. The bounds
for the three prescribed gates do not optimize over a controllable
gate, phase or observation time. In particular the three-gate zero does not imply an
ambiguity given the complete traces studied in Sec.~\ref{sec:popinv}.
\ssec{Calibration of the Ramsey response on a continuous interval}
\label{sec:coherence}

\subsection{A uniform error for each quadrature}

We give the details for $r=\cos\theta$ in the direct and mediated
families, including the open model of Eq.~(\ref{eq:refcond}).
The forces are as in the Letter, all hopping amplitudes are real
and $\theta$ is on the lower force. In a normalized occupation
basis $H_{\rm eff}(-\theta)=H_{\rm eff}(\theta)^T$. The diagonal
element of the exponential is even in $\theta$ for both ideal
and lossy dynamics. This argument needs no spatial symmetry of
the decay rates. It does not imply the same symmetry for a
probability with unobserved vibrations in a lossy device.

Set $J=1$. Propagate all Fourier labels $|f|\le16$, multiplying
each component by $e^{\ii f\theta}$ upon evaluation. A creation on
the lower bridge shifts $f$ by one and an annihilation shifts
it by minus one. Use all ten electronic sites, total occupation
at most 18, and basis powers of $b_i^\dagger/2$ for the endpoints
and $b_a^\dagger/\sqrt8$ for the mediator. Denote by $w_i$ the
basis norm rounded upward to the next multiple of $2^{-12}$,
where $i$ now ranges over all retained labels. The norm before
rounding is
$\sqrt{n_u!n_d!n_a!/ (4^{n_u+n_d}8^{n_a})}$ with $n_a=0$
for two modes. The upper sum
$U(v)=\sum_i w_i(|\Rea v_i|+|\operatorname{Im} v_i|)$ bounds the
physical state norm at every $\theta$.

The step polynomial of Sec.~\ref{sec:corner} now uses 96 steps
of $\tau=1/16$, degree $m=30$ and grid $2^{-78}$. In the
open model round each decay rate in Eq.~(\ref{eq:refcond})
downward to a multiple of $10^{-10}$. The floors are checked
using 25 terms and the next-term error in the alternating series
for $\pi=16\arctan(1/5)-4\arctan(1/239)$. For bounding this
change alone use a comparison generator with the rates modified
only for $N\le18$. Both semigroups are contractive and the
difference of generators is bounded by $19\times10^{-10}$.

Let $\partial$ contain both bridges at $N=18$ and the lower
bridge at $|f|=16$, taking the union. The omitted output per
physical basis vector is bounded by $2g\sqrt{19}<6.4$.
On inputs up to the cutoff a full column has norm below 94,
including losses. For example, the free energy is bounded by
$18\norm K=54$, the electronic, gate and dispersive terms
together by $2+3+1.8$, the forces by 6.4 and the decay by 1.
The uniform contribution to the amplitude error in a step is
therefore bounded by
\begin{equation}
 2m\,2^{-78}\sum_i w_i+
 6.4\,\tau\sum_{j=0}^{m-1}\frac{U(v_j|_{\partial})}{j+1}
 +\frac{94\tau}{m+1}U(v_m)+
 \tau\,19\times10^{-10}\,\mathbf 1_{\rm loss}.
 \label{eq:coradius}
\end{equation}
This follows by integrating the residual at fixed $\theta$ as
in Eq.~(\ref{eq:residual}). The integer computation
\code{coherence.cpp} stores the weighted boundary and last
coefficient sums. The script \code{verify_coherence.py} checks
them, the rates and the amplitudes against a second propagation.
We average the approximate values at $\pm\theta$ and project
onto $(\cos\phi,\sin\phi)$, which cannot increase the uniform
radius. The coefficients of $\cos(f\theta)=T_f(r)$ give a
Chebyshev polynomial $P$ of degree at most 16. For a difference
of two settings we add their radii to obtain $\eta$.

\subsection{From a function bound to a derivative bound}

Let $F=W_\phi$. To control $F'$ expand in the forces about the
number-conserving generator, including its diagonal loss and
dispersive terms. Every interval between forces is contractive
on each number layer. At occupation $j$ the creation and
annihilation parts have norms at most $g\sqrt{j+1}$ and
$g\sqrt j$, since the electronic projectors are orthogonal.
A vacuum-to-vacuum term of order $2k$ contains $k$ creations
and $k$ annihilations. The sum of the products of the ladder
factors over allowed sequences is $(2k-1)!!$. Each lowering
can contract with any unmatched raising, counting all pairings.
The ordered time volume is $t^{2k}/(2k)!$. Thus the two-setting
contribution is bounded by $b_k=2z^k/k!$, $z=(gt)^2/2$.
The estimate holds at every finite cutoff, and each fixed order
stabilizes once the cutoff exceeds $k$. The uniformly convergent
series represents the vacuum amplitude in the limit.

Transposition holds order by order. A balanced sequence has
$|f|\le k$, so each contribution is a real polynomial of degree
at most $k$ in $r$ after projection. Apply the Markov polynomial
inequality to the difference of $P$ and the partial series
through $k=R=56$, and then to each remaining term. This gives
\begin{equation}
 \norm{F'-P'}_\infty\le
 R^2\left(\eta+\sum_{k>R}b_k\right)+\sum_{k>R}k^2 b_k .
 \label{eq:ampderiv}
\end{equation}
Starting at $n=R+1$ the tails have ratio bounds $z/(n+1)$
and $z(n+1)/n^2$, respectively. With $Jt=6$ we have $z=7.3728$.
This second step is essential because a function error alone
does not bound derivatives.

We used two rational enclosures for $P'$. First, evaluate it at
$i/512$, $-512\le i\le512$, and enlarge the extrema by
$\sum_j |P_j|j^2(j^2-1)/(3\cdot1024)$ for Chebyshev coefficients
$P_j$. This bounds interpolation by $\norm{P''}_\infty/1024$.
Second, express $P'(2u-1)$ in the Bernstein basis on $0\le u\le1$
and bisect four times by de Casteljau subdivision. Each value
lies between the smallest and largest coefficients on its
subinterval by positivity and the partition of unity. Add
Eq.~(\ref{eq:ampderiv}) in both cases. Table~\ref{tab:ram} gives
rounded bounds at the chosen phase.

\begin{table}[hbt]
\centering
\caption{Uniform bounds for the Ramsey observables at $Jt=6$,
$(\cos\phi,\sin\phi)=(12,5)/13$. The first two error columns
are for $W_\phi$. The two lower bounds for its slope are from
the separate polynomial enclosures. The last column uses the
positive gate alone. Slopes precede assignment errors.}
\label{tab:ram}
\begin{tabular}{llrrrrr}
\toprule
Link&Model&$\eta$&Eq.~(\ref{eq:ampderiv})&Mesh&Bernstein&$\min\partial_rR_+^\phi$ lower bound\\
\midrule
Direct&Ideal&$4.11\times10^{-7}$&0.001287&0.04718&0.04727&0.0477\\
Direct&Loss&$1.02\times10^{-6}$&0.003192&0.02707&0.02714&0.0272\\
Mediated&Ideal&$1.71\times10^{-8}$&0.000054&0.01433&0.01441&0.0144\\
Mediated&Loss&$6.55\times10^{-8}$&0.000206&0.00893&0.00898&0.0143\\
\bottomrule
\end{tabular}
\end{table}

\begin{figure}[!htbp]
\centering
\includegraphics[width=\linewidth]{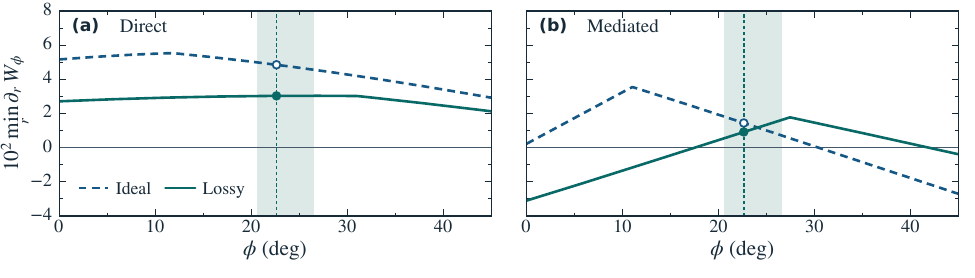}
\caption{Phase calibration at $Jt=6$. The minimum slope of
$W_\phi$ before assignment is evaluated from the polynomials
at 4097 equally spaced values of $r\in[-1,1]$ for (a) direct and (b) mediated
exchange. The vertical line marks $\tan\phi=5/12$ in Fig.~4
of the Letter. The shaded interval $3/8\le\tan\phi\le1/2$
preserves the ordering in both networks, with and without
the modeled loss.}
\label{fig:phasewindow}
\end{figure}

We chose a common phase using the scan in Fig.~\ref{fig:phasewindow}.
To prove monotonicity throughout the shaded interval set
$u=\tan\phi$. Before normalization the derivative is affine in $u$.
Divide $(1,u)$ by $9/8$ to keep its norm below one. At $u=3/8$
and $1/2$ the smallest lower bounds among the four cases are
0.00500 and 0.00702, respectively. Linearity and positive
normalization give strict monotonicity for all intermediate
phases in the first quadrant.

For $\phi=0$ the mediated lossy model has slopes of opposite
sign at $r=\pm1$. A phase known only to lie in the permitted
interval guarantees the ordering but does not identify which
calibration to use. The code \code{rotated.py} checks these signs.

Other choices of time and gate work. For $Jt=21/8$ the cosine
contrast $L_{\rm R}$ has lower slopes $0.00859,0.00717$ in the two
closed models and $0.00456,0.00596$ with loss, in direct,
mediated order. At $Jt=6$ the corresponding lower slopes for
$X_{\rm R}$ are $0.0849,0.0188$ and $0.0416,0.0102$. These bounds use
the same method. In the closed model the ungated quadrature is
independent of $r$. Site-dependent decay can mix the channels
and gives a small ungated background in Fig.~4(a),(b) of the Letter.

\subsection{A fixed unknown overlap}\label{sec:fixed}

Take two independent copies of the direct dimer. In normal
modes of energies $(J,3J,J,3J)$ let
\begin{equation}
 f_u=\frac{g}{\sqrt2}(1,1,0,0),\qquad
 f_d=\frac{g}{\sqrt2}(-r,r,-\sqrt{1-r^2},\sqrt{1-r^2}) .
 \label{eq:realoverlap}
\end{equation}
Here $r$ is a fixed geometric overlap. The forces are real for
all $-1\le r\le1$, so Eq.~(4) of the Letter applies throughout
this family. In the phase scan only the endpoints have real
couplings. The local spectra, joint equal-time law and complete differential
measure agree with those of the direct phase model at the same
$r$. Its imaginary cross spectrum, however, vanishes. In the
closed overlap model we obtain
$0.0502<\partial_r W_\phi<0.0784$ on $[-1,1]$. The proof in
\code{blind_sample.py} uses the circular basis and weighted
residual described below to project both quadratures
of the positive-gate amplitude. The ungated term is constant
by Eq.~(\ref{eq:blind}) and coincides with that of the direct
dimer. Nine independent propagations in the basis of the two
dimers agree within $8.8\times10^{-13}$. At $r=0$ the two
models give $W_\phi=-0.100267$ and $-0.098577$ for overlap and
phase, respectively, with uniform errors below $10^{-6}$.
The identical differential spectrum therefore does not
determine this finite-time reading outside the chosen family.

\paragraph{Occupation basis for the overlap check.}
For the real overlap of Eq.~(\ref{eq:realoverlap}) let
$\beta=\arccos r$ and write
$b_{j,\pm}^\dagger=(b_j^\dagger\mp\ii b_{j'}^\dagger)/\sqrt2$
for the two dimer copies. In this basis the creation parts are
\begin{equation}
 \frac{g}{\sqrt2}(b_{u,+}^\dagger+b_{u,-}^\dagger),\qquad
 \frac{g}{\sqrt2}(e^{\ii\beta}b_{d,+}^\dagger+
                      e^{-\ii\beta}b_{d,-}^\dagger).
\end{equation}
Use powers of $b^\dagger/\sqrt2$ for every circular mode,
number and Fourier cutoffs 22, step $1/16$, degree 32 and
a $2^{-108}$ grid. In Eq.~(\ref{eq:coradius}) use the
integer ceiling of each physical basis norm, with norms
$\sqrt2$ for the exterior electronic orbitals, and use
$32/5$ and 84 for the boundary and last-column prefactors,
respectively. The one-particle norm $3J$ and cutoff 22 give
$3(22)+2+3+2g\sqrt{23}<84$ at $J=1$.
Here the boundary includes both active bridges at the number
cutoff and the lower bridge at either Fourier cutoff.
The sum of omitted creation and annihilation norms is below
$2g\sqrt{23}<32/5$. The positive-gate state error from
this residual is below $6.30\times10^{-10}$.
Switching $\beta$ to $-\beta$ exchanges the two circular copies.
Each order $2k$ is now of degree at most $2k$ after projection.
Use $R=112$ and multiply the right side of
Eq.~(\ref{eq:ampderiv}) by four. The ungated term is constant
and contributes no derivative uncertainty.
\ssec{Diagnosing coupled modes in a superconducting array}\label{sec:hardware}
\subsection{Device mapping and frequency conventions}

The apparatus considered here is a proposed combination of components.
The ten-transmon experiment of Rosen \textit{et al.}~\cite{array}
realized the electronic graph of Fig.~1(a) using parametrically
activated hopping, with $J/2\pi=2$ MHz in the published experiment.
The one-excitation sector emulates the electronic particle. The
cavity modes below are \emph{additional} degrees of freedom. The
present calculation is a prediction in an effective rotating frame.
No data from an assembled interferometer with these extra modes are
used.

The source $c_0$ is A1 (QB6), $u,d$ are B1 and C1 (QB10 and QB7),
and the gate $c_1$ is A2 (QB11). A0 and A3 terminate the array.
The simulated bonds have the real half-flux signs of
Eq.~(\ref{eq:hop}). The particular placement of a minus sign on
one bond of a diamond is a gauge choice. We use the array data in
Table~\ref{tab:array} as a nonuniform set of noise and readout inputs.

\begin{table}[hbt]
\centering
\caption{Transmon inputs transcribed from Table SI of the Supplemental
Material of Ref.~\cite{array}, also available in
\href{https://arxiv.org/pdf/2410.07878\#page=15}{the authors' preprint}.
Times are in $\mu{\rm s}$. The last two columns are probabilities of
a correct ground or excited assignment. $T_{\phi,E}$ is used only
for a sensitivity test.}
\label{tab:array}
\begin{tabular}{ccccccc}
\toprule
Site&Qubit&$T_1$&$T_{2,R}$&$T_{\phi,E}$&$F_{gg}$&$F_{ee}$\\
\midrule
A0&1&25.7&3.4&9.8&0.967&0.916\\
B0&5&8.0&2.9&10.8&0.960&0.932\\
C0&2&17.4&2.7&8.5&0.958&0.928\\
A1&6&15.9&3.9&12.2&0.962&0.940\\
B1&10&12.0&1.2&3.7&0.962&0.927\\
C1&7&11.4&1.9&5.7&0.953&0.876\\
A2&11&18.3&1.3&2.9&0.967&0.937\\
B2&15&17.1&2.0&5.4&0.963&0.930\\
C2&12&17.4&2.3&6.3&0.962&0.888\\
A3&16&13.3&2.4&6.7&0.965&0.939\\
\bottomrule
\end{tabular}
\end{table}

A gated longitudinal force demonstrated by Touzard \textit{et al.}~\cite{force}
has the rotating-frame form
$\zeta_i(P_i-\tfrac12)(b_i+b_i^\dagger)-\chi_i P_i b_i^\dagger b_i$.
The reported pulse scale $\zeta_0/2\pi=1.28$ MHz and residual
$\chi/2\pi\simeq0.10$ MHz provide reference values. The resonator
there was intentionally lossy, with $1/\kappa=100$ ns.
An additional phase-locked drive $+\zeta_i(b_i+b_i^\dagger)/2$
cancels the unconditional displacement in the proposed device. This
drive must also be calibrated in the zero-excitation sector.
Detuning the force drive from its local mode sets the desired
positive diagonal energy $2J$. The two forces set the quadrature
references.

Phase-controlled beam splitters have been implemented in
circuit QED~\cite{beam,graaf}. In the convention of Eq.~(1)
of Ref.~\cite{graaf}, the coefficient of $b_u^\dagger b_d$ has
magnitude $g_{\rm bs}/2$. The reported maximum
$g_{\rm bs}/2\pi=2.05$ MHz corresponds to a hopping of
$1.025$ MHz. We therefore scale the \emph{entire} electronic
and bosonic problem to $J/2\pi=1$ MHz. This assumes that the
parametric hopping can be reduced while maintaining the flux and
the coherence parameters. The following design values are frequencies in MHz,
with each angular frequency divided by $2\pi$,
\begin{align}
 (J,K_{ii},g,s\epsilon,\chi)/(2\pi)&=(1,2,0.64,3s,0.10)\ {\rm MHz},\nonumber\\
 |K_{ud}|_{\rm D}/(2\pi)&=1\ {\rm MHz},\qquad
 |K_{ua}|_{\rm M}/(2\pi)=|K_{ad}|_{\rm M}/(2\pi)=1/\sqrt2\ {\rm MHz}.
 \label{eq:units}
\end{align}
The mode conversion pumps are referenced to the difference of the
two force-frame frequencies. Rephasing the lower mode transfers
$\theta$ to $K_{ud}$ or $K_{ad}$, respectively. When testing two matched endpoints one may step this last
pump phase by $\pi$, or reverse the lower force and its cancellation
tone together. In the single-sample inference both forces and all
exchange phases are held fixed.
The storage time $T_c=100\,\mu{\rm s}$ is a design assumption.
The two cavity lifetimes of Ref.~\cite{graaf} are 347 and
$108.5\,\mu{\rm s}$ in the reported configuration. The quoted
storage lifetimes, force, dispersive coupling and hopping are not
a simultaneous operating point demonstrated in those papers.

\subsection{A measurement sequence}

The signal requires one final readout, at A1. Hopping remains
active throughout the interrogation. The all-ground state
supplies a reference on the same array if the unconditional
drive is canceled. No bridge or cavity measurement enters
the estimator. Separate access for preparation, control and
calibration remains necessary. The static gate is an effective
detuning held fixed within each run.

\begin{enumerate}
\item With the forces off, measure the graph hopping amplitudes
and flux. Calibrate A2 at $0$ and $+3J$ against the same energy
reference. Check suppression of arrival at A2 after injection
at A1. Log shifts in hopping, phase and site energies as the
gate changes.
\item Measure the oscillator frequencies, exchange rates, conditional
number shifts and linewidths with all relevant pumps on. Check
each force separately with its bridge empty and occupied.
Verify cancellation with both bridges empty. Compare the two
single-bridge Ramsey responses under the proposed change of
sample, using independent calibration data.
\item Reset the array and cool the modes. At A1 prepare the equal
superposition in Eq.~(\ref{eq:ram}). Apply hopping, mode exchange
and both forces at fixed gate for $6/J=0.95493\,\mu{\rm s}$.
Freeze evolution and apply a local analysis rotation with
$\cos\phi=12/13$, $\sin\phi=5/13$ relative to the preparation.
Read the unconditional A1 bit. Track phase with the source isolated.
Interleave settings in randomized blocks and record actual timings.
\item First compare the four endpoint settings by
Eq.~(\ref{eq:decision}). Test disconnected exchange as a separate
null control. The conditional assumptions require independent
checks of systematic error. For a calibrated unknown use only
the electronic gate at unchanged drive phase and withhold the
programmed value until the estimate is recorded. A known phase
used to validate a response curve is not an unknown parameter.
\end{enumerate}

Reserve two times for tests after the calibration is fixed.
At each gate $s$, measure the endpoint difference $\delta_s$
of Eq.~(\ref{eq:score}) at phases $0,\pi/2$ with the
sign convention set by the isolated source. For the direct link
the predicted pair at $s=+$ is $(0.01889,-0.00694)$ at $Jt=3$
and $(-0.03102,0.01431)$ at $Jt=4.5$. For two links the pairs are
$(-0.00402,-0.01058)$ and $(-0.01756,-0.00538)$.
They include loss and assignment. The magnitude of each ungated
pair is below 0.0017. These checks use additional trials.
The script \code{ramsey_checks.py} evaluates the predictions
from independent normal-mode propagation. A discrepancy outside
calibration and sampling error would call the device model into
question, even if the primary comparison succeeded.

The largest integration uncertainty is maintaining all these
interactions together. Sidebands, pump-induced heating, transmon
leakage, unwanted couplings to readout resonators and switch-on
transients have to be characterized in the assembled hardware.
We do not simulate the microwave waveforms or the full transmon
Hamiltonian.

\subsection{Master equation and observation model}

In the one-electron block use
$\wt H_s=H_s-\chi\sum_{i=u,d}P_i n_i$, $n_i=b_i^\dagger b_i$,
and the unnormalized density matrix $\varrho$. For
$\mathcal D[B]\varrho=B\varrho B^\dagger-\{B^\dagger B,\varrho\}/2$,
\begin{align}
 \dot\varrho={}&-\ii[\wt H_s,\varrho]
 +\sum_{j=1}^{10}\left(\gamma_j\mathcal D[P_j]\varrho
             -\frac{\{P_j,\varrho\}}{2T_{1,j}}\right)
 +\kappa\sum_m\mathcal D[b_m]\varrho,\nonumber\\
 \gamma_j={}&2/T_{2,R,j}-1/T_{1,j},\qquad \kappa=1/T_c .
 \label{eq:open}
\end{align}
The index $m$ includes all storage modes. In numerical units every
rate in inverse microseconds is divided by $2\pi$ for the 1 MHz
hopping. This Markov approximation gives the measured single-site
Ramsey scale for coherence with the vacuum. It does not establish
that the noise is white. Relaxation carries the electron to the
vacuum with no subsequent electronic repumping. Hence
$p_j=\Tr(P_j\varrho)$, with no division by $\Tr\varrho$.
The ten physical sites are kept because unequal dephasing rates
can mix the nominal cages.

Equation~(\ref{eq:open}) is an effective rotating-frame model.
It propagates $T$, the conditional forces and the residual
$-\chi P_i n_i$ together, including their noncommutation and
fluctuations of the represented storage modes. It does not evolve
the microwave pumps or derive the frame displacement from a
laboratory circuit. Driven couplings can accompany ac Stark
shifts~\cite{floquet}, and photon fluctuations in a dispersively
coupled resonator can dephase a qubit~\cite{photons}. No extra
drive-dependent site shifts or dephasing rates from omitted modes
are inferred here. With hopping and all pumps active, measure
the dressed site energies, hopping phases, linewidths, residual
displacements and coherence times for each sign setting. Use
the residual shifts and rates after accounting for the explicit
mode dynamics to avoid counting the same dephasing twice.

At a detector with assignment probabilities $(F_{gg},F_{ee})$
the excited assignment probability is
$p^{\rm det}=\alpha+\mathcal V p$, where $\alpha=1-F_{gg}$ and
$\mathcal V=F_{gg}+F_{ee}-1$. The published fidelities also include preparation and readout-decay
contributions. We treat them as an effective binary channel for a
sensitivity calculation, with no additional preparation-error factor.
Thus a stable A1 detector gives
$\alpha=0.038$, $\mathcal V=0.902$. Its offset cancels in each
difference. For A2 the corresponding values are 0.033 and 0.904.
In Fig.~4(a),(b) of the Letter both the ideal and lossy curves
include this A1 channel. In Fig.~\ref{fig:fourmode} all measurements
are ideal.
\subsection{A four-setting test of the gate increment}\label{sec:increment}

Let $a_s(r)=\alpha+\mathcal V(1+R_s^\phi(r))/2$ denote the
excited assignment probability after the analysis rotation.
Prepare the two matched endpoints A ($r=1$), B ($r=-1$) and
measure each at $s=0,+1$. Define
\begin{equation}
 \delta_s=a_s(1)-a_s(-1),\qquad
 S_\pm=\delta_+\pm\delta_0,\qquad
 \min(S_+,S_-)=\delta_+-|\delta_0|.
 \label{eq:score}
\end{equation}
Here $\delta_s$ abbreviates $\delta_{s\epsilon}(1)$ in the
notation of Fig.~4 of the Letter, with $\epsilon=3J$. With the A1 assignment channel and
the ten-site model the predicted $(\delta_0,\delta_+)$ are
$(-0.001051,0.030577)$ and $(0.002289,0.029573)$.
The lower bounds on the minimum, after both endpoint errors
of both gates are included, are $d=0.0295,0.0272$.

Use all shots, including losses. Suppose the absolute bias
of \emph{each combination} is at most $b$ under both hypotheses.
For independent binary counts in the four cells, define
\begin{equation}
 h=\sqrt{\tfrac12\ln(40)\sum_i n_i^{-1}},\qquad
 \text{accept a positive increment only if}\quad
 \widehat S_+>h+b\quad\text{and}\quad\widehat S_->h+b .
 \label{eq:decision}
\end{equation}
Each outcome enters a combination with weight $\pm1/n_i$.
The one-sided Hoeffding bound is $\exp(-2h^2/\sum_i n_i^{-1})=1/40$
for each direction tested~\cite{hoeffding}. Under the null
$\min S_\pm\le0$ at least one combination must cross its bound
falsely. Under $\min S_\pm\ge d$ and $d\ge2(h+b)$ a miss requires
one of two lower-tail events. A union bound gives at most 5\%
error in either case. No independence between the two combinations
is needed. With $N/4$ shots per cell, $h=\sqrt{8\ln(40)/N}$ and
$N=4\lceil8\ln(40)/(d-2b)^2\rceil$ suffices for $d>2b$.

\begin{table}[hbt]
\centering
\caption{Sufficient total Ramsey trials. The first three columns
test Eq.~(\ref{eq:score}) at indicated bias bounds. The final two
estimate one continuous parameter with zero bias and a known
calibration. All columns use $\mathcal V=0.902$ and the ten-site
loss model. Numbers are bounds on required shots under the
specified assumptions, with no optimization of time or estimator.}
\label{tab:precision}
\begin{tabular}{lrrrrr}
\toprule
Network&$b=0$&$b=0.002$&$b=0.005$&$R_+^\phi$ only&$W_\phi$\\
\midrule
Direct&135\,644&181\,540&310\,440&1\,227\,000&4\,984\,000\\
Mediated&159\,556&219\,316&399\,016&1\,109\,000&11\,451\,000\\
\bottomrule
\end{tabular}
\end{table}

The ideal null applies to the endpoint contrast $\delta_0$.
The A1 count itself can be nonzero. A significant residual flags
a departure from the ideal comparison but leaves its origin open.
A positive result at one time cannot establish identical ungated
spectra. A separate equivalence test would require a prespecified
tolerance for $|\delta_0|$ and, for a frequency-dependent claim,
additional times. The bias allowance must include changes in the
single-bridge responses and reference and readout errors. Setting
a numerical value for $b$ does not establish it experimentally.
Calibration runs, independent controls and repeated looks at the
data carry additional costs.

\paragraph{Using the source as the gate.}
As a separate control, detune A1, A2 or both by $3J$, keeping
the other parameters of Eq.~(\ref{eq:open}) and the Ramsey
phase reference fixed. At $Jt=6$, the predicted endpoint
contrast $a(1)-a(-1)$ for A1 alone is $-0.01424$ for direct
exchange and $-0.00783$ for mediated exchange. For equal
detunings the respective values are $-0.00045$ and $0.00018$.
Both vanish in the ideal model by Sec.~\ref{sec:graph}.
The script \code{source_diagnostic.py} propagates the coherence
in the local oscillator basis at total occupation cutoffs
10 and 12. These calculations compare gate positions at the
two real endpoints. The calibration and trial counts for
Fig.~4 refer to A2 alone.

\paragraph{Precision for an unknown sample.}
The final two columns of Table~\ref{tab:precision} target
$|\delta r|\le0.1$ for direct and $0.2$ for mediated exchange,
giving $0.1J$ centroid or $0.1J^2$ variance accuracy at 95\%
confidence. For target tolerance $a_r$, a true slope bounded
below by $m$ and a polynomial error $\eta$, a sufficient
statistical radius in assignment units is
$a=\mathcal V(ma_r-2\eta)/2$. Indeed, clipping to the
range of the approximate monotone curve is nonexpansive. Compare
the curve to the physical signal at the true and estimated
parameters and use the lower slope. For a known absolute baseline
the upper bound on the error probability is $2e^{-2Na^2}$.
For $W_\phi$ with two equal cells it is $2e^{-Na^2/2}$.
For the lossy models \code{precision.py} rounds the $W_\phi$
slope bounds in Table~\ref{tab:ram} down to $0.027$ and $0.0089$
and uses $\ln40<3.689$. A single setting saves
shots only when its baseline is known. The two-setting difference
eliminates an additive offset common to the two assigned means.

\paragraph{Diagnosing mode correlations at the source.}
In Fig.~4(a),(b) of the Letter we change $r$ at fixed
detuning. In Fig.~4(c) we keep the forces and exchange fixed
on each sample and interleave the A2 detunings. Subtract
the two A1 probabilities at $Jt=6$ and infer $r$ from the
calibration in Sec.~\ref{sec:coherence}. This predicts the
ideal visibility in a separate hold with the same forces and
hopping off,
\[
 a_+(r)-a_0(r)=\tfrac12\mathcal V W_\phi(r),\qquad
 -\ln V_{ud}(\pi/J)=\frac{g^2}{9J^2}
 \begin{cases}
 20+16r & \text{(D)},\\
 10(1-r) & \text{(M)} .
 \end{cases}
\]
D and M denote direct and mediated exchange. For complex
creation amplitudes the weights $|f_{u\alpha}-f_{d\alpha}|^2$
in Sec.~\ref{sec:arm}, in units $g^2$, are $1+r,1-r$ at
$J,3J$ for D and $(1-r)/2$ at both frequencies for M.
The $2J$ mode completes a period at $Jt=\pi$. Thus the
tolerances above imply errors below $0.073,0.092$ in
$\ln V_{ud}$. For each network \code{source_diagnostic.py}
checks the inversion on 17 simulated A1 mean pairs and the
visibility by independent Fock propagation at 17 phases.

The two open circles in Fig.~4(c) use the same assigned
probability difference $a_+-a_0=-0.020$. In D this gives
$r\simeq0.472$ and $V_{ud}\simeq0.285$, whereas in M it gives
$r\simeq-0.703$ and $V_{ud}\simeq0.461$. Thus an increase in the
source signal predicts decreasing visibility for D and increasing
visibility for M. Identification from a single difference
requires the network and its calibration. Equation~(4) of
the Letter concerns the entire spectrum for real forces.

For M at $r=0.5$, \code{example_counts.py} simulates $4\,040\,977$
and $4\,033\,594$ excited A1 assignments in $5\,725\,500$ trials
per setting at $v=0,3J$, respectively. The horizontal
coordinate of the black point is the sample value
$10^2(\hat a_+-\hat a_0)=-0.12895$, compared with the
mean $-0.10262$. Adding the uniform
calibration error to the two-sided Hoeffding radius,
\code{ramsey_readout.py} inverts the curve and maps the $r$
interval to visibility. With zero systematic bias it gives
$\hat r=0.481$ and $\widehat V_{ud}=0.789$ (95\% interval
$[0.769,0.812]$, input $0.796$). Allowing an absolute bias of
$0.002$ in $a_+-a_0$ widens the interval to $[0.723,0.878]$.
This interval describes the inference from source counts.
There is no independent measurement of visibility in this
simulation. The calibration includes loss, while the visibility
refers to the closed force model. Total decoherence of an encoded qubit
also depends on other noise channels.

\subsection{Phase reference, empty-branch motion and preparation}\label{sec:drive}

\paragraph{Reference drift.}
For a common analysis phase error $\Delta\phi$ the change in
$S_\pm$ is at most
$0.451|\Delta\mathcal A_+\pm\Delta\mathcal A_0|\,|\Delta\phi|$.
Here $\Delta$ is the endpoint difference. Including the uniform
radii, the prefactor is below 0.033 for both networks at the
nominal lossy point (\code{precision.py}). With independent
unknown shifts of size at most $\lambda$ in four settings,
the worst-case bound is $4(0.451)\lambda$ by
$|\mathcal A_s|\le1$. Using the entire $b=0.002$ allowance for
that source of error alone gives a sufficient $\lambda$ of
$0.0011$ rad. This conservative bound motivates interleaving
and independent phase tracking. A gate-dependent offset is
not canceled by a common-mode subtraction.

\paragraph{Residual unconditional drive.}
Let $f=(g,0,\ldots,qg)^T$ with the two entries on the end
modes. Apply a residual force $b^\dagger u f+\hc$ in both
electronic branches, with complex fractional error $u$.
The reference branch no longer stays in the original vacuum.
In a common displaced frame the reference is dark again. Solve
\begin{equation}
 \dot\beta=-(\ii K+\kappa I/2)\beta-\ii u f,\qquad \beta(0)=0.
 \label{eq:resdrive}
\end{equation}
Substituting $b_i\mapsto b_i+\beta_i$ in the conditional terms
of $\wt H_s$ changes the local creation coefficient to
$f_i-\chi\beta_i$ and adds the site energy
$2\Rea(f_i^*\beta_i)-\chi|\beta_i|^2$. Terms common to both
branches cancel in the reduced coherence. The displacement
derivative and damping terms cancel the unconditional linear
drive by Eq.~(\ref{eq:resdrive}). We integrate the remaining
time-dependent equation without postselection.

\begin{table}[hbt]
\centering
\caption{Largest absolute change of $S_+$ or $S_-$ from its
nominal predicted value, in detected probability units. Each
row changes one assumption. The two edge rows have the same
rise and fall shape but different total durations.}
\label{tab:drive}
\begin{tabular}{lrr}
\toprule
Perturbation&Direct&Mediated\\
\midrule
Residual drive $u=0.01$&0.001562&0.000474\\
Residual drive $u=0.01\ii$&0.000015&0.000016\\
Residual drive $u=0.03$&0.004538&0.001386\\
Initial mean occupation 0.02 per mode&0.000835&0.000844\\
20 ns edges, duration $6/J$&0.003294&0.002679\\
20 ns edges, equal integrated envelope&0.000164&0.000163\\
\bottomrule
\end{tabular}
\end{table}

In the direct network, $u=0.03$ shifts $S_+$ by $-0.004538$,
more than twice the example bias allowance $b=0.002$.
At $u=0.01$ the largest shift uses $78\%$ of that allowance
for direct exchange and $24\%$ for mediated exchange. The dependence
on phase and network in Table~\ref{tab:drive} precludes a
common tolerance inferred from one setting alone.

The calculations in \code{reference_drive.py} use DOP853 and
total occupation cutoffs 8 and 10. The largest change of the
complex coherence is $1.11\times10^{-7}$ or less. At
$u=0.01+0.018\ii$ we also evolve the complete off-diagonal
density block in the undisplaced frame at two gate--sign
pairs. At cutoffs 8 (direct) and 7 (mediated) the results
differ from the displaced calculation by less than
$2.8\times10^{-8}$. A small final occupation in the reference
branch alone cannot certify the phase accumulated during the
trajectory.

\paragraph{Initial mode occupation and finite switching.}
For independent thermal occupations of common mean $\bar n$
we propagate the full off-diagonal density block, including
$\kappa\sum_i b_i\rho_{1,0}b_i^\dagger$ with a zero-temperature
reservoir during the sequence. In a network of $m$ modes the
initial total number $l$ has weight
$\binom{m-1+l}{l}\bar n^l/(1+\bar n)^{m+l}$. The right branch
can only lose quanta. We retain $l\le3$ and omit the remainder
without renormalization. At $\bar n=0.02$ the omitted mass is
less than $2.15\times10^{-6}$, hence contributes at most
$3.9\times10^{-6}$ to either detected combination.

Separately, let $T$, $s\epsilon$, both forces and mode exchange
share a $\sin^2(\pi t/2\tau)$ rising edge of duration $\tau$
and its time-reversed fall. Keep the diagonal mode energies,
dispersion and loss rates constant. Inserting the edges within
$6/J$ shortens the integrated envelope by $\tau$. Increasing
the duration to $6/J+\tau$ restores its area. The two rows of
Table~\ref{tab:drive} show the effect at $\tau=20$ ns.
The simulations also cover 10 and 40 ns. In \code{preparation.py}
the largest change of a detected endpoint difference from
cutoff 8 to 10 is below $1.54\times10^{-7}$. At cutoff 8 an
independent normal-mode calculation with a different vectorization
and extrapolated midpoint exponentials checks 48 thermal and
20 ns edge cases within $1.7\times10^{-10}$ in complex amplitude
(\code{edges_check.py}). These are numerical stress tests. The
slope proofs in Sec.~\ref{sec:coherence} refer to the nominal
generators only.

\begin{figure}[hbt]
\centering
\includegraphics[width=\linewidth]{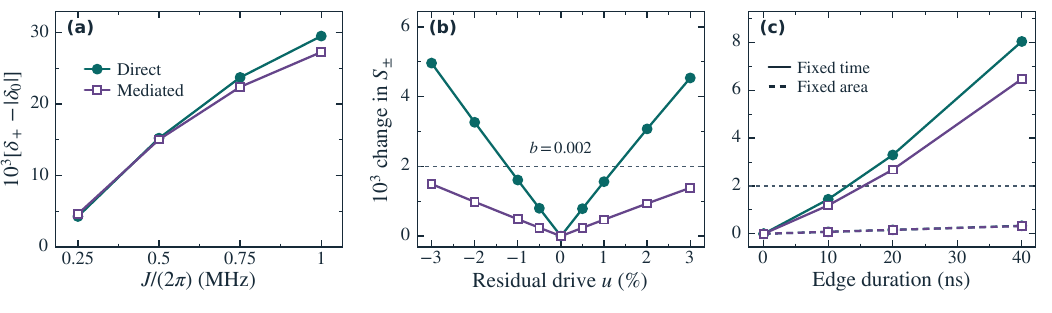}
\caption{Design tolerances for the Ramsey test in detected
probability units. (a) Reducing the common hopping scale lengthens
the experiment at fixed $Jt=6$. The physical $\chi$ and decay rates
stay fixed. (b),(c) Largest absolute change among $S_+$ and $S_-$
when adding a real residual drive or two smooth switching edges,
respectively, at $J/(2\pi)=1$ MHz. In (c) the vertical scale
is the same quantity as in (b). Horizontal dotted lines show
a possible total bias allowance. Each symbol is a propagation.
Lines joining the symbols guide the eye.}
\label{fig:hardware}
\end{figure}

\paragraph{Exchange and storage requirements.}
Figure~\ref{fig:hardware}(a) shows a fallback if a 1 MHz
direct hopping is unavailable. At $J/(2\pi)=0.75$ MHz the
target force becomes 0.48 MHz, the positive gate 2.25 MHz and
the duration $1.273\,\mu{\rm s}$. The predicted margins are
0.02374 and 0.02240. With independently confirmed lower margins
of 0.0237 and 0.0224, the four-setting test at $b=0.002$ would
require at most 304\,168 and 348\,668 trials, respectively.

The A1 measurement allows the participating modes to serve
as storage throughout the sequence. At the nominal hopping,
replacing each storage mode by a
short-lived mode with $T_c=100$ ns as in Ref.~\cite{force}
reduces the two margins from 0.02953 and 0.02728 to 0.01212
and 0.00064. The latter falls below $2b$ for $b=0.002$,
so the stated worst-case test cannot be guaranteed by increasing
the shot count. This variation tests the lifetime of the modes
that mediate the signal. It does not model added readout wiring
or quantify Purcell loss. Keeping $T_c=100\,\mu{\rm s}$ and increasing
$\chi/(2\pi)$ to $1.07$ MHz, comparable in magnitude to a
dispersive coupling of Ref.~\cite{graaf}, gives 0.02583 and
0.00996. Changing its sign gives 0.01780 and 0.00251.
These are separate substitutions, not specifications of a
single demonstrated device. In \code{operating_points.py}
the largest change in complex amplitude from cutoff 16 to 20
at positive $1.07$ MHz is below $1.6\times10^{-10}$. For all
other settings the change from 10 to 14 is below
$4.6\times10^{-9}$. A normal-mode implementation agrees at
cutoff 10 to $5\times10^{-13}$ over the 72 input settings.
\ssec{Information in source occupations}\label{sec:pop}

\subsection{The ungated occupation can respond earlier than the spectrum}

Only $\Rea\langle\xi_u|\xi_d\rangle/2$ in Eq.~(\ref{eq:which})
can change under a relative force reversal. Assume the real
endpoints of a local exchange path of length $\ell$, a harmonic
vacuum and the unbiased half-flux hopping of Eq.~(\ref{eq:hop}).
The probabilities are even in time. Put $k=2\lceil\ell/2\rceil$.
Each half of an overlap contributing to the change requires at
least two hops and one force. An extra force pair or two more
hops at total order $6+k$ would leave at most $k-2<\ell$
vibrational actions for the cross contraction.

With $a$ such actions, the contribution from bridge $i$ with
two hops and one force is
$2J^2(-\ii t)^{3+a}(a+1)H_m^a F_i\ket0/(3+a)!$.
There are $a+1$ placements before and after the return hop.
Use $(a+1)/(3+a)!=\int_0^1 x^{a+1}(1-x)\,\dd x/a!$ in
the product of the two branches. Then
\begin{equation}
 \Delta p_0^0(t)=2J^4\,\Delta C_k\,S_k\,t^{6+k}+\bigo(t^{8+k}),
 \qquad S_k=\frac{(-1)^{k/2}}{k!}\int_0^1\!\!\int_0^1
 x(1-x)y(1-y)(x-y)^k\,\dd x\,\dd y .
 \label{eq:passive}
\end{equation}
Here $S_0=1/36$ and $S_2=-1/720$. In both endpoint pairs in
Table~\ref{tab:weights} the first term is
$J^4\Delta d_2\,t^8/720$. In the mediated case this precedes
the ninth-order change in the gated spectrum. Cancellation of
$\Delta C_k$ can postpone the onset. The programs
\code{orders.py} and \code{channels.py} check these orders on
electronic graphs with four and ten sites and in a normal-mode
representation of the two networks.

There is also an ungated inverse for these specific networks.
In the normal modes of the upper trimer write $p_{\bf n}$ for
its probability of returning to the middle site with occupation
$\mathbf n$. The lower trimer gives the same amplitude times
$(-1)^{n_*}e^{\ii\theta|\mathbf n|}$, where $n_*$ counts quanta
at $J$ for direct and $2J$ for mediated exchange. Thus
\begin{equation}
 p_0^0=\tfrac12\sum_{\bf n}p_{\bf n}
 \left[1+(-1)^{n_*}T_{|\mathbf n|}(r)\right].
 \label{eq:ungated}
\end{equation}
At $Jt=3$ the derivative lies between $-0.02378$ and $-0.00551$
for direct and between $0.01544$ and $0.02180$ for mediated
exchange. To check this, \code{ungated_exact.py} propagates
only the upper trimer. The hub has norm one, the other two
electronic basis vectors have norm $\sqrt2$, and each creation
is scaled by the corresponding normal-mode force coefficient
divided by $g$. Use 48 steps of $1/16$, degree 34, total number
20 and grid $2^{-122}$. The weighted residual method uses
bounds $16/5$ on the omitted coupling at the bridge and 84
on the final column. The probability errors are below
$8.43\times10^{-11}$ and $1.75\times10^{-12}$. Apply the
argument of Eq.~(\ref{eq:ampderiv}) on the forward and reverse
branches with $z=(2gt)^2/2$, one probability, order 80 and
mesh $1/2048$. A separate ten-site calculation
(\code{check_models.py}) agrees within $5.1\times10^{-13}$ at
the tested points. The time and calibration matter for both
population and coherence measurements.
\subsection{Two complete occupation traces with known local spectra}\label{sec:popinv}

For the closed half-flux cage, real linear couplings, a harmonic
vacuum and a bounded frequency band, suppose the individual local
force spectra are known. They may differ between the bridges.
Let $P_n(v)=\partial_t^n p_v(0)$ denote the $n$th derivative of
the source occupation at static potential $v$. For $v_1\ne v_2$,
\begin{align}
 P_{6+k}(v_1)&=4(-1)^{k/2}J^4(k+2)(k+5)C_k+E_k,
       &&k\ \text{even},\nonumber\\
 P_{7+k}(v_2)-P_{7+k}(v_1)&=
 -4(-1)^{(7+k)/2}J^4(v_2-v_1)\binom{k+3}{3}C_k+O_k,
       &&k\ \text{odd}.
 \label{eq:popinverse}
\end{align}
The two remainders contain only electronic parameters, local
moments and $C_{j<k}$. Both lines use even time derivatives.

On the forward and backward branches of the occupation, a cross
contraction of order $k$ needs two forces, four hops and $k$
vibrational actions. At order $6+k$ there is no gate. Two forces
on the same branch would give the vanishing $(T^2)_{ud}$.
With one force on each branch, the coefficient is the overlap
integral of Eq.~(\ref{eq:passive}) multiplied by $2J^4(6+k)!$.
For even $k$ the integral without its prefactor is
$2/[(k+1)(k+3)(k+4)(k+6)]$, giving the first line.
After gate subtraction a leading term also needs one gate.
With four hops, forces on separate branches leave no way to
reach the gated hub. Both forces and the gate must be on a
single branch. The four slots, two visit orders and the two
branches give the second line. All other contractions in these
equations have lower cross index.

One can therefore solve for $C_0$ from the sixth derivative,
$C_1$ from the eighth derivative difference, $C_2$ from an
individual eighth derivative, and continue. Compact support
fixes the real cross measure. The code \code{population_inverse.py}
uses exact Fock propagation on ten physical sites and a separate
six-orbital contraction expansion. It recovers 88 moments for
eight models ($0\le k\le10$), including unequal local spectra.
This inverse assumes two full time traces and known local spectra.
It gives no sampling precision guarantee.

\subsection{A check on population calibration}\label{sec:correlated}

Let $L(r)=p_0^+(r)-p_0^-(r)$ and $X(r)=[L(r)-L(-r)]/2$.
In Eq.~(\ref{eq:open}) use independent jumps
$\sqrt{(1-\lambda)\gamma_j}P_j$ and one common jump
$\sqrt\lambda\sum_j\sqrt{\gamma_j}P_j$. The off-diagonal
recycling coefficient for sites $i,j$ increases by
$\lambda\sqrt{\gamma_i\gamma_j}$. At the direct test point
$r=11/16$ take the noiseless mean of $X$ with the phase step
$\arccos r\mapsto\arccos r+\pi$. Infer $r$ by piecewise linear
interpolation of the 17 equally spaced model means computed
at $\lambda=0$. The absolute errors are $0.00157,0.07236,0.15005$
for $\lambda=0,0.25,0.50$. The rates at each site remain fixed.
This tests a change of calibration, with no claim about the
actual noise correlations of an array. A fresh calibration
could absorb a stable change. The script
\code{dephasing_check.py} uses cutoff 10 in this comparison.
A separate Kronecker calculation (\code{open_cross.py}) agrees
within $10^{-14}$ at cutoffs 3 and 4 for $\lambda=0.5$.

These observations concern what the instruments measure.
A nonzero Ramsey increment by itself does not certify that the
vibrational state is nonclassical. Driven classical coordinates
with backaction can also produce gate-dependent responses.
\ssec{Numerical verification and data}\label{sec:checks}

We use units $J$ and $1/J$ and cut off the \emph{total}
occupation. The convergence tests below check implementations
independently of the rigorous enclosures.

\paragraph{Exact moments.}
On a 24-site ring \code{moments.py} propagates scaled Gaussian
integers in unnormalized occupation states. It tests 63 sets of
phases, scales and gate strengths, 63 static biases and equality
of the passive moments through order 14 at 21 settings.
\code{distance.py} uses local modes. In normal modes,
\code{ladder.py} and \code{comparisons.py} test the inverse,
Eq.~(\ref{eq:d9}), cutoff dependence and the sensitivity of
empirical moment estimates to the spectral tails.

\paragraph{General graph and equilibrium tests.}
The powers in \code{transfer_order.py} use unnormalized occupation
states, including doubled modes with integer thermal weights at
$\beta J=\ln 2$. All 270 graph, bath and gate settings agree with
the first-change formula or the zero-transfer criterion through
the tested orders. The tests include 45 zero-transfer settings,
orders $m=1,\ldots,6$ and 36 nontrivial checks of Eq.~(\ref{eq:loop}).
The 99 additional cases in \code{remote_source.py} have $p=2,3,4$,
including a cancellation of shorter paths to one bridge.
In \code{volterra.py} the left side of Eq.~(\ref{eq:variation_moment})
comes from two endpoint propagations. The right side uses projected
powers at five interpolation nodes with exact integrated polynomial
weights. Through order 14 at most four additional pairs fit on the
cage, so the five-node quadrature is exact. All 90 coefficients
match for vacuum and thermal cases at three gates. These are
finite algebraic checks of the kernel, separate from the continuum
proof in Sec.~\ref{sec:inject}.

\paragraph{Closed dynamics.}
For the phase and overlap families, respectively,
\code{phase_lift.cpp} and \code{overlap_lift.cpp} generate
the states used in \code{certify_family.py} and
\code{extra_certificate.py}. A separate exponential action
in six orbitals at cutoff 18 reproduces the direct $L$
polynomial within $6\times10^{-13}$ at 41 values of $r$.
An eight-cell ring at cutoff 13 agrees within $6\times10^{-11}$.
For the mediated network \code{width.py} uses three normal
modes at cutoff 13 and agrees within $5\times10^{-13}$ at
21 values of $r$. Increasing cutoff 14 to 18 changes the two
endpoint curves by less than $3\times10^{-12}$ on the sampled
grid $0\le Jt\le8$.

\paragraph{Letter figures.}
For Fig.~2(a),(b), \code{spectral_curves.py} uses the mode parities
$(q,-q,q)$ under bridge exchange. Their product over occupied
quanta selects the free or gated hub, leaving three electronic
orbitals per occupation. The line weights are squared source
components of the eigenvectors. Increasing cutoff 11 to 14 changes
the $0.055J$ Gaussian display on 2001 energies by less than
$1.44\times10^{-11}/J$. The four unbroadened endpoint amplitudes
at $Jt=6$ agree with ten-site propagation within
$3.1\times10^{-13}$. Moments use unbroadened lines. For Fig.~3 see
Sec.~\ref{sec:springs} and for Fig.~\ref{fig:fourmode} see
Sec.~\ref{sec:four}. Figure~4 uses \code{onoff_polynomial.csv}
for the response curves and \code{quadrature.py} for the symbols
in (a),(b). In (c), \code{source_diagnostic.py} evaluates the
curves and inverts the simulated counts of Sec.~\ref{sec:increment}.
Figure~\ref{fig:phasewindow} uses the same response polynomials
for the cosine and sine quadratures.
At cutoff 12, $Jt=21/8,6$ and 17 values of $r$, ten-site
local-mode propagation matches both polynomial components
within $1.82\times10^{-10}$. In the oscillator eigenbasis,
\code{normal_basis.py} checks 88 projections at $Jt=6$
within $1.8\times10^{-10}$.

\paragraph{Visibility and hub occupation.}
For Fig.~2(c), \code{path_visibility.py} propagates the conditional
states in local modes by Chebyshev expansion. At $Jt=j\pi/8$,
$j=0,\ldots,16$, each total cutoff 12, 16 and 20 gives the visibility
of Sec.~\ref{sec:arm} within $3\times10^{-13}$. With hopping on,
$p_1^0$ at $Jt=3$ on ten sites changes by less than $10^{-12}$
across cutoffs. At $\beta J=\ln 2$, a thermal trace with 64 levels
per normal mode agrees with the analytic visibility within $10^{-12}$
for both signs, also with the lower force scaled by 0.7.
The script checks the band bounds, integrates uniform bands and tests
the first unequal moment on a three-site chain and a single diamond. For all 21 cases of \code{spring_ring.csv},
we compute $\ln(V_{ud}^{\rm A}/V_{ud}^{\rm B})$ in traveling waves
at $Jt=0.01j$, $j=1,\ldots,5$. Dividing by $(Jt)^2$ and interpolating
in $(Jt)^2$ gives both coefficients in Sec.~\ref{sec:thermal_sums}
within $10^{-10}$ for $J=1$.

\paragraph{Reproduction.}
Only site and component inputs come from experiment.
All new responses and counts are simulated. In \code{repro/},
\code{python3 interference/reproduce.py check} verifies bounds
and plots archived trajectories. Use \code{full} to regenerate
them or \code{bash reproduce.sh} to include inputs and controls.
\code{experiment/ramsey_readout.py} tests Eq.~(\ref{eq:decision})
on unconditional counts.
\bibliography{supplement}